# Between AI colonialism and intelligence import substitution: the rent, hold, bargain, or make choices of countries in the AI periphery

Martin Hilbert

University of California, Davis; Dpt. of Communication; GG Computer Science; Chair DE Computational Social Science; ORCID 0000-0003-0809-6361; Hilbert@UCDavis.edu

December 2026

## Abstract

Knowledge distributions between center and periphery have long been at the heart of international development, and now generative AI commodifies knowledge creation itself: it turns data into knowledge at the press of a button, and a few firms in two centers sell it by the token. What can developing countries in the AI periphery do about it? Drawing on development theory, this paper argues that the periphery’s question moves from the terms of trade to the terms of use: who may learn from the use, who may withdraw the service, and who is paid. The default, importing the service as offered (rent), leaves all three terms with the AI center, while most users pay in data and attention rather than money: a passive dependence that amounts to AI colonialism without force. Three routes, each with a precedent in development policy, lead away from it: at their furthest, importing the product (hold) manages the dependence, negotiating the terms of use (bargain) with market size or joint action makes it mutual, and import substitution and export (make) bring a country into the AI center, in one layer. As practiced, most cases on record still return to importing intelligence as a digital service, and the routes are complements in a mix that starts with moves every country can make alone and early. Sovereignty over an intelligent machine is the capacity to choose the terms of its use.

# 1. Introduction: this time is different, because knowledge itself is commodified

## 1.1 Things are happening, fast

At a workshop I taught on AI agents for construction company owners in South America, an elderly gentleman told me how excited he was about ChatGPT (GPT-4o). Some 40 years ago, he had developed a proprietary anti-seismic technology that made him a great living, and, ready to pass it on to his sons, he had the chatbot turn his hand-scribbled engineering notes into shiny PDFs. I interjected that he had hopefully used the paid enterprise version and turned off the retraining permission, and he answered excitedly: “No! That’s the best part: it was for free!” Well, was it free for his sons’ future profit margin?

Still thinking about what such knowledge transfer means for economies in the AI periphery, I took an Uber to my next appointment, and the driver talked about rising fees in Chile. Uber is the largest transport company by market cap (CompaniesMarketcap, 2026), yet it owns almost none of the cars and does not consider its drivers employees. It controls a digital twin of every car, driver, and trip, and the AI that directs the real ones in the AI periphery from the AI center. Of every $10 a rider pays, the driver keeps as little as $5, which covers the car, fuel, and insurance; Uber sends the rest North, up to half in markets where it dominates and roughly a quarter where it still fights incumbents (SI, Table S1). Its added value is centered in San Francisco, and the AI that prices and dispatches the next ride worldwide is mainly computed in the United States (Uber, 2026). Driving a taxi, washing a bedsheet, manufacturing a product, or composing a hit song still creates value, but in the AI paradigm the rent is kept at the headquarters of Uber, Airbnb, Amazon, Alibaba, and Spotify, essentially AI companies that sell intelligence without the physical weight of cabs, beds, inventories, or even song ownership (Goodwin, 2015; Hilbert, 2023).

The term “AI colonialism” started to infiltrate my thinking, and I do not seem to be alone. The discussion about ‘digital sovereignty’ among developing nations intensifies (Jiang & Belli, 2024; UN ECLAC, 2026a). When I shared my thoughts in closed-door meetings with high-level officials of international development and financial institutions in Washington, D.C., a heated discussion ensued, and one of the Directors intervened, without a shadow of a doubt in her voice: “I don’t care. If only one little girl can be saved from abuse because AI watches over a taxi ride, and if only one family can safeguard this winter’s harvest from El Niño because of additional intelligence, I don’t care if the intelligence comes from San Francisco or is produced locally in the South. It will be worth it”. She has a point. But could both be achieved? In 2025, India’s farm ministry sent nearly 38 million farmers AI monsoon forecasts built on two open-access models and more than a century of the country’s own rainfall records, and 31-52% of farmers changed their planting decisions (PIB, 2025, 2026). In 2026, the government launched its own AI-enabled monsoon forecasts, citing 40% improvement in accuracy (Ministry of Earth Sciences, 2026).

Such anecdotes are promising, but is that what governments mean when they aspire to ‘digital sovereignty’, as declared at the recent Latin American and Caribbean Ministerial Conference (UN ECLAC, 2026b)? At the conference, a private sector representative from Uruguay explained that the country is widely seen as a model of energy sovereignty, generating 98% of its electricity from domestic renewable sources (SOAS, 2025). At the same time, it imports essentially all the machines that convert hydro, wind and biomass into energy (Gobierno de Uruguay, 2019; Montevideo Portal, 2026): five foreign firms, four of them European, supplied every one of its wind farms (Parrilla, 2017), and a single Austrian firm supplied the chemical recovery systems of the three main biomass pulp mills (Andritz AG, 2020). What are ‘sovereignty’ and ‘independence’ in a highly interdependent world?

## 1.2 Same same but different

The arising discussions echo the century-old debates of international development on progress and dependency, and on growth and equality. Although it sounds like the tiring hype-cry of every development wave, it seems that ‘this time it’s different, for real.’ This is because the current wave commodifies knowledge creation itself: machine learning converts data into knowledge at the press of a button, and “knowledge is at the core of the wealth of nations” (Hidalgo, 2025, p. 13). This affects all longstanding theories about local capabilities, industrial capacities, and institutionally embedded knowledge, and could reshape the center-periphery structure of international development.

None of the logic is new in its parts. Prebisch (1950) and Singer (1950) already asked who keeps the gains of technical progress when the periphery depends on high-knowledge imports, and the stack of tech layers that AI runs on goes back to the OSI model of the 1980s (ISO, 1984). What is new is the traded product: intelligence itself, metered by the token (a word fragment) or by the month, sold on terms that differ by account and country, and in part released as weights (the trained model) that an economy can hold locally.

If developing countries stay passive, this dependence is deeper than any that development theory has described, because what they rent is the capacity to turn data into knowledge. If they act, the opportunity is large, for two reasons. Knowledge creation from local data is commodified too, so a public agency can adapt an open model to its own records at a cost it can pay (Section 4.2). Besides, algorithms are institutions, mechanisms that shape behavior (Just & Latzer, 2017; Mendonca et al., 2024; North, 1991), with much potential in economies where rules are written but often not effectively enforced (Brinks et al., 2019) (Section 5.1).

Standing on the shoulders of iconic development thinkers, this paper argues that, for the import of intelligence, the periphery’s question moves from the terms of trade to the terms of use: who may learn from the use, who may withdraw the service, and who is paid. Four routes answer it. To import the service (rent) as offered is the default, here called passive (or licensed) dependence: it resembles AI colonialism (Hao, 2022), but without force, since nobody is compelled and most users pay in data, attention and psychological processes rather than money. On a gradient “from passive dependency to managed interdependence” (UN ECLAC, 2026a, p. 19), a country can also import the machine learning product (hold), a released model kept at home; negotiate the terms of use (bargain), as the 1970s rules on technology imports did; or take up import substitution and export (make), which draws on theories that go back to the 1950s.

The paper draws on earlier work on raw data and digital intelligence (UNCTAD, 2019), data colonialism (Couldry & Mejias, 2019), the divide in data-based knowledge (Hilbert, 2013), AI and developing countries’ terms of trade (Korinek & Stiglitz, 2021), and UN ECLAC’s historical work (which shaped much of my thinking) and newer perspectives on the outflow of informational value (Jordan, 2026; Páez Jiménez, 2026). Its review is built on basis of primary documents (filings, terms of service, laws, and official statistics) and the academic literature (SI, method statement). Section 2 elaborates the theory, Section 3 the default, Section 4 what the AI periphery can do, and Section 5 the mix, who might rule AI, what could refute the thesis, and the answer on sovereignty.

# 2. Theory: the question moves from the terms of trade to the terms of use

Figure 1 sets the machine the periphery bought in 1950 beside the model it rents in the mid-2020s and asks both the same three questions.

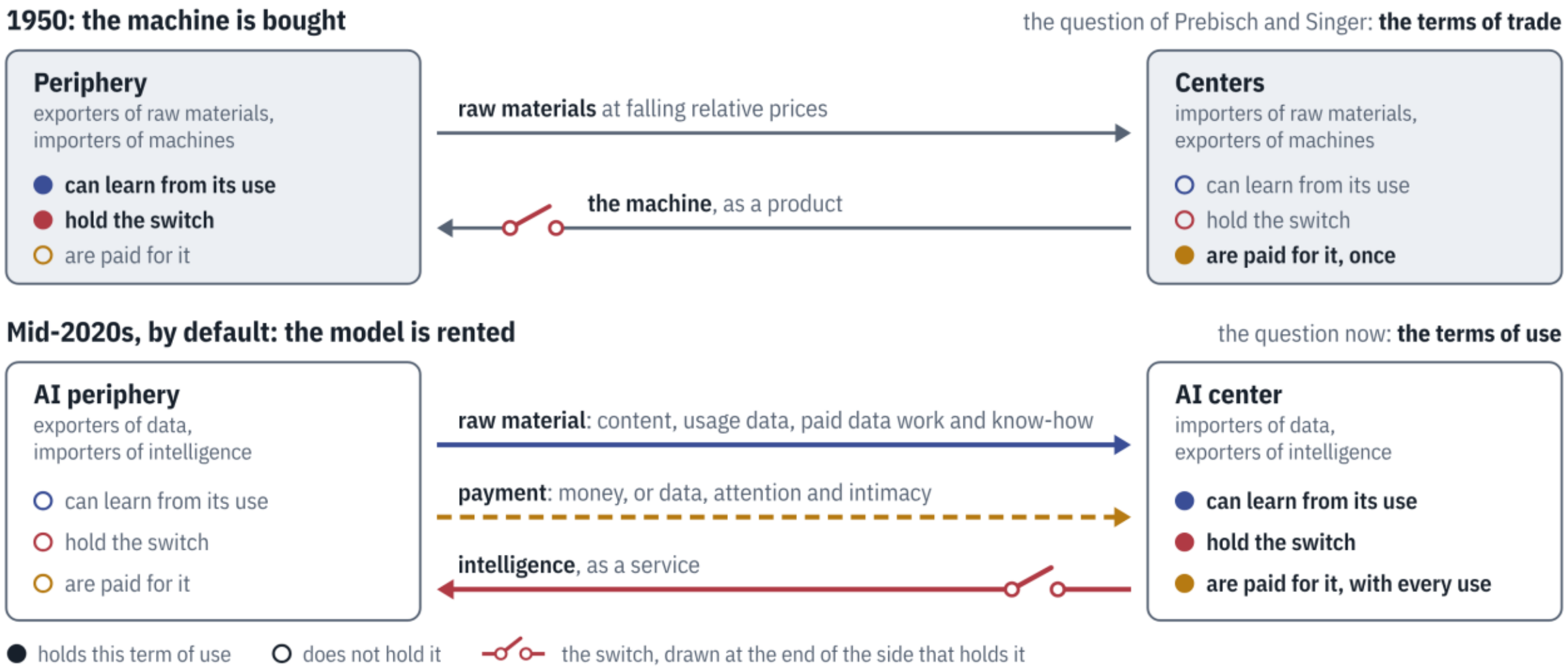

**Figure 1. In 1950 the buyer of a machine held two of the three terms of its use; in the mid-2020s, when intelligence is imported as a digital service, its providers and their home states hold all three by default.** Every

box lists the same three terms: who can learn from the use, who holds the switch, that is, who may withdraw what is used, and who is paid for it. A filled dot marks the side that holds a term, and an empty dot the side that does not. Above: the exchange that Prebisch (1950) and Singer (1950) studied, in which the periphery exported raw materials and imported manufactures, and the question was the terms of trade. The machine was imported as a product: it was paid for once and stayed with its buyer, who could learn from it, a premise that the later schools of catching up share (Section 2.2). Below: the same exchange for a model imported as a digital service, that is, rented with a license, as it stands by default in the mid-2020s, the early years of the AI revolution. The raw material is exported as data (blue), the payment is made with every use (golden, dashed), and intelligence returns as a service that the provider or its home state can switch off (red). The colors and marks continue to be the same in subsequent Figures 2 and 4. Visualization through Python with Claude Fable.

## 2.1 In 1950 the question was who is paid: the terms of trade

In 1950, the well-known Prebisch-Singer thesis, often remembered as a law of falling commodity prices, asked who keeps the gains of technical progress. Those gains, wrote Singer, then a UN staff economist, go “either to producers (in the form of rising incomes) or to consumers (in the form of lower prices)” (Singer, 1950, p. 478), and between industrial and underdeveloped countries these are different people: “The producers are at home; the consumers are abroad” (1950, p. 479). Prebisch, soon head of the UN’s Latin America Secretariat, reached his explanation independently (Toye & Toye, 2003, p. 463) and concluded that “the centres kept the whole benefit of the technical development of their industries” (Prebisch, 1950, p. 10). The measure was the terms of trade, what the periphery’s raw materials would buy of the centers’ manufactures: in Figure 1, who is paid. Prebisch set aside two objections: the innovators were “in no way obliged to share its fruits”, and the technique “is at the disposal of those with the capacity and perseverance to assimilate it” (1950, pp. 9–10). AI has a counterpart to each, in the rents that finance the frontier (Section 3.3) and in open weights (Section 4.2).

The answer of the time consisted in assimilating the technique by importing the machines that carried it, not by making them. Prebisch saw “no sound economic reason for setting up capital goods industries” while imported machines could still raise productivity (Prebisch, 1950, p. 58), and later evidence agrees that imported equipment raised latecomers’ productivity (Coe et al., 1997). The case rested on the machine coming as a physical product, paid for once (Figure 1, upper panel). Two more questions were asked of an imported machine: who learns from its use, and who can take it away.

## 2.2 The other two terms came with the machine: its buyer could learn from it and keep it

In 1950, Singer wrote that the most important contribution of an industry is “not its immediate product” but perhaps its effect on the general level of education, skill, and “store of technology”, and manufacturing supplies “the growing points for increased technical knowledge” (Singer, 1950, p. 476). In 1971, he underlined even more “the nature and distribution of technological power” (Singer, 1984, p. 284). Hirschman had asked the third question already in 1945: who can stop the trade. For him, “the power to interrupt commercial or financial relations” is “the root cause of the influence or power position which a country acquires in other countries”, as it is of their dependence on that trade (Hirschman, 1945, p. 16). What a country gains from a trade is what a stoppage would take from it, so the gain and the dependence are “merely two aspects of the same phenomenon” (1945, p. 18).

The later schools of catching up dispute how far ahead of its comparative advantage a country should aim, but none objects to keeping the import open and learning from its use (Hidalgo, 2023; Rodrik, 2004): “a latecomer country can borrow technology from the advanced countries at low risk and cost” (Lin, 2012, p. 350) (SI, Table S2). This agreement rests on three clauses: the user, not the maker, learns from the imported machine; the machine stays once bought; and it reports nothing to its maker.

## 2.3 A rented model learns from its user, can be withdrawn and is paid for with every use: the terms of use

The lower panel of Figure 1 is the core of this article: an information age update to the 1950s industrialization flows, where the periphery exported raw materials, the centers processed them, and manufactures were sold back. As digital networks transmit at the speed of light (Castells, 1999), the AI paradigm runs on digital rails: the raw material is data and processes, the processing is training, and what comes back is intelligence, including AI agents, as a metered service. In other words, the AI periphery exports data and imports intelligence, while the AI center does the reverse. The data are an export in substance only: the guidance for the 2025 System of National Accounts treats observed information as “in general having no value, except if they are purchased”, and books a data asset where the firm that compiles it resides, so the users’ country records neither an export nor an asset (UN DZTT, 2023, p. 3).

On this panel, the 1950 argument on prices reverses for the import of intelligence: behind the frontier, the gains of technical progress are passed on to users in lower prices (Section 3.3). Singer explained the price trend of his time only after ruling out differences in real cost, a possibility that “can be dismissed” (Singer, 1950, p. 477). In AI, falling real cost is the likeliest cause of the price fall at a fixed capability, so his cause does not carry over, but his question of where the fruits go does. The argument on learning also holds, in reverse: the technology still arrives without the ability to produce its next generation, but where the buyer once learned from the machine, the product now learns from its buyer (Section 3.1). And where the machine stayed, the service can be withdrawn at the click of a button, by its provider or the provider’s home state (Section 3.2).

A rented model breaks all three clauses: it learns from its user, can be withdrawn, and with every use reports to its maker and is paid for again. For the import of digitally delivered intelligence, the periphery’s question therefore moves from the terms of trade to the terms of use. On the export side, cheap machine cognition might lower the price of the routine cognitive work that developing countries sell (Korinek & Stiglitz, 2021), which, unfortunately, no series measures yet (SI, S2.3). The grievance of 1950 was a price; in the AI paradigm, the price is where the periphery gains, and the inequality sits in terms that someone writes: standard terms, contracts, licenses, and laws.

## 2.4 Dependence comes in degrees, and the test is the capacity to choose the terms of use

For Cardoso and Faletto (1971), dependence lies in who decides: in decisions on a country’s production and consumption taken, at the extreme, according to the dynamics and interests of the developed economies. It does not mean stagnation: as Cardoso insisted, “there can be development and dependence and that there exist more dynamic forms of dependence than those characterizing enclave or quasi-colonial situations” (Cardoso, 1977, p. 20). Nor does it lie in the imported object: for Fajnzylber (1990, p. 166), a society is modern less through the objects that spread in it than through the institutions that select and evaluate them. The test is therefore not who makes the intelligence but the capacity to choose the terms of use. This points back to Sen’s (2000, p. 3) view of development as “a process of expanding the real freedoms that people enjoy”, in which individuals “need not be seen primarily as passive recipients of the benefits of cunning development programs” (p. 11); a country’s capacity to choose counts as far as their freedoms depend on it.

That capacity comes in degrees, and Hirschman’s question gave the scale: what would a stoppage cost, and whom? A country that makes the most of its strategic position, he wrote, will try to create conditions which “make the interruption of trade of much graver concern to its trading partners than to itself” (Hirschman, 1945, p. 16). In short, dependence is the relative cost of an interruption. In passive dependence, a country takes the terms as offered and has nothing to set against a stoppage. In managed dependence, it has lowered what a stoppage would cost it, the national level of the “managed interdependence” (UN ECLAC, 2026a, p. 19). In mutual dependence, leaving would cost the supplier too. And a country becomes part of the AI center when others depend on what it makes.

AI center and AI periphery are thus roles of one relation, not lists of countries, and a country holds them layer by layer: it can be paid in one layer and import on terms set abroad in the next. Lall’s (1975) two criteria, elaborated in a sympathetic critique of the dependency school, ask more of the concept: features “not found in non-dependent ones” (Lall, 1975, p. 800), and an adverse effect on development. On the first, rich importers of intelligence share the role (Section 3.4), so the degrees form, in his words, “a scale rather than a unique condition of dependence” (1975, p. 803). On the second, the gains of using AI are measured (Section 3), but what a country loses by using it on terms set abroad is not yet (SI, Table S12; Section 5.3).

# 3. The default: importing intelligence as a service at default leaves all three terms with the AI center

The default is the first route: to import the digitally delivered service (rent) as its providers offer it. A country on this route uses models trained, owned and run in the AI center, at the model layer mostly in the United States and China (Stanford HAI, 2026), and writes none of the clauses on price, data, access or continuity. Nobody is compelled, and the Director of the introduction certainly has a point: the gains of such use are clear and measured, from 15% more productive support agents, mostly in the Philippines (Brynjolfsson et al., 2025), to 16% fewer diagnostic errors in Kenyan clinics (Korom et al., 2025), chatbot answers for teachers in Sierra Leone at 98% less cost than loading a web page (Björkegren et al., 2026), and 1.5 to 2 years’ worth of schooling from six weeks of AI tutoring in Nigeria (De Simone et al., 2025). Figure 2 opens the center’s box of the map (Figure 1) into the six layers of a stack (Hilbert, 2001; ISO, 1984), each buying from the one below: minerals and energy, chips, compute, data, models and applications.

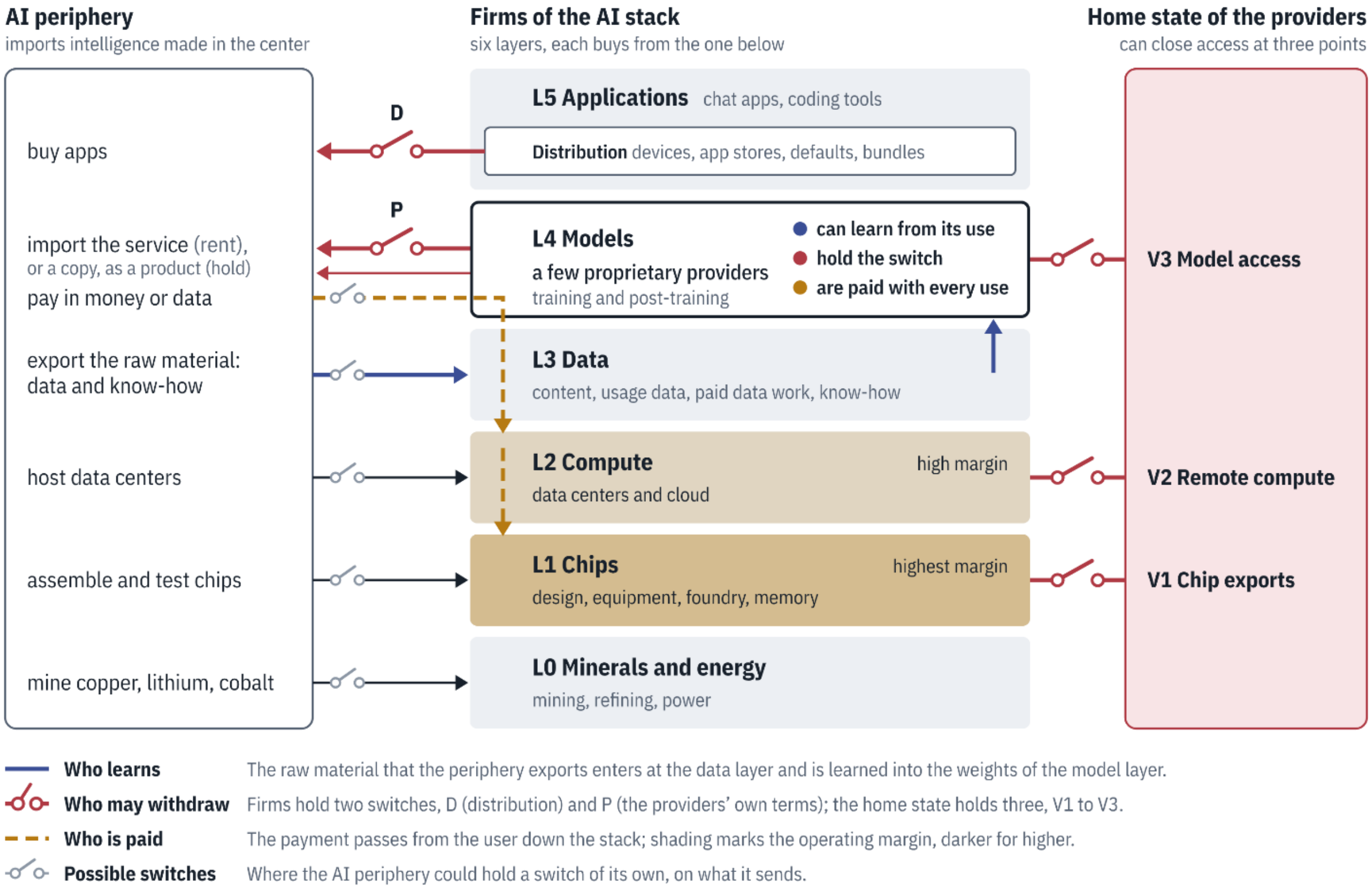

**Figure 2. The AI periphery meets the three terms of use at the model layer, while the switches reach down to the chips and a good part of the profit is collected upstream, i.e., in chips and memory.** The stack opens the center’s box of the map (Figure 1) into its layers, each layer an industry of the AI stack, and the providers’ home state, as seen from the AI periphery. Middle: six layers, from upstream minerals and energy (L0), downstream to applications (L5); the three dots in L4 are those of the center’s box in Figure 1. Who learns (blue): at L3 the periphery

exports the raw material, the four inputs of Figure 1, and the weights of L4 learn from them. Who may withdraw (red): the mark of an open switch stands at each point where access can be closed. Firms hold two: P, the providers’ own terms by country and ownership, and D, distribution, a sublayer of applications where defaults are set and users are locked in (CMA, 2024). The providers’ home state holds three, drawn for the United States (Section 3.2). V1 (chip exports) and V2 (remote compute) are standing rules: some 2026 rules require licenses for advanced chips going to certain countries, exempt operators headquartered in the United States, and limit the computing power that data centers anywhere may give to firms headquartered in China (U.S. Bureau of Industry and Security, 2026). V3 (model access) has no binding rule, but was already used early on in the form of a directive closing two Anthropic models to foreign nationals for 18 days in 2026 (Anthropic, 2026b), and OpenAI held GPT-5.6 Sol to trusted partners at the government’s request (OpenAI, 2026e). China runs a parallel stack under its own rules and is not drawn. Who is paid (golden, dashed): the user pays in money or in data, attention and other behavioral and psychological patterns, and the money passes from the model layer down to compute and chips. Shading shows the operating margin, darker for higher, in chips and memory (NVIDIA, 2026; SK hynix, 2026; TSMC, 2026) and in cloud (Alphabet, 2026; Amazon, 2026). These are peaks of a memory and investment cycle, after earlier losses. The gains of the model layer (L4) are expected by its owners and investors, but the layer currently runs a loss (Anthropic, 2026d) and the gains are not yet kept as operating profit. Black arrows: what else developing countries supply; in chips and memory, firms of the periphery sit inside the stack (Section 3.3). Visualization through Python with Claude Fable.

## 3.1 Who learns: the periphery exports the raw material in the act of use, and the learning stays in the weights

Four inputs enter the models at the data layer (Figure 2, blue): content, usage data, paid data work and know-how. Content and usage data carry no monetary price, and paid data work a low one, a median of US$0.80 to US$2.00 an hour in surveys in Kenya and India (Rani et al., 2024). Know-how is captured when work is done with the tool, as in the engineer’s anecdote. This is what the capability literature calls tacit knowledge (Polanyi, 1966), traditionally “embedded in brains and human networks” because it is “hard to transfer” (Hausmann et al., 2011, p. 8,16).

An assisting AI agent learns from examples, like an apprentice who watches the master: its training can single out the “successful behaviors of the top performers, including those they tacitly apply” (Brynjolfsson et al., 2025, p. 901), and its memory keeps the individual user’s “personal preferences, corrections and information that took time to gather” (OpenAI, 2026f). Since 2024, the watching has reached the screen: in Microsoft's Recall, “a snapshot of your active screen will be saved every few seconds” (Microsoft, 2026), and OpenAI’s Chronicle “runs background agents to build memories from screen captures… [which] helps Codex learn how you work: the tools you use, the projects you return to, and the workflows you rely on” (OpenAIDevs, 2026). Agents are also taught by means of demonstration, as with Google's “’teach and repeat,’ where you can show it a task once and it learns plans for similar tasks in the future” (Pichai, 2025), or Anthropic's Cowork, where “Claude turns the recording into a skill it can run again” (Anthropic, 2026a).

The property and reuse of such skills depend on the permission settings, and there is currently no “FDA for algorithms” (Tutt, 2017) to oversee how such know-how advances the so-called agentic harness (Ng, 2026), which wraps the AI model without, strictly speaking, retraining it (the focus of privacy settings). The share of developing countries is not publicly measured (SI, Table S3), but in one study about AI learning from support conversations, “89%” of a sample of thousands of workers that an AI assistant learned from were outside the United States (Brynjolfsson et al., 2025, p. 902).

Two things set this raw material apart from that of 1950. First, it is exported in the act of use. The periphery of 1950 sold raw materials and bought manufactures in two transactions; nowadays one act does both: “Each user interaction generates data that can be used to train better models” (World Bank, 2026, p. 211). Second, the learning stays in the weights, as processing is learning in the literal sense: training turns content into weights, and post-training turns users’ accept and reject signals and workers’ processes into the skills of AI agents, both kept where the models are trained.

Who may learn from the use is written in the license, and by default the provider may; the line follows the respective type of account. Many generative AI services, US and Chinese alike, “use your content to train our models” (OpenAI, 2026a) by default; most let the user opt out in the settings, some offer no opt-out (King et al., 2025), and only costly business accounts are excluded by default (SI, Table S4).

Could the periphery withhold this raw material? Original data might become scarcer, and the data of the world’s majority more valuable to the center: models degrade when trained on their own output, and one projection has training sets reach the stock of public human text between 2026 and 2032 (Shumailov et al., 2024; Villalobos et al., 2024). Synthetic data does not end the need, since it comes from models trained on real data (Abdin et al., 2024; Jordan, 2026). But the volume of the flow is unmeasured, no single supplier is indispensable, and nothing can be withheld once it is in the weights (SI, S3.1). By default the periphery holds no switch on what it sends; the pale switches on its side of Figure 2 mark where one could stand.

## 3.2 Who may withdraw: firms hold two switches and the home state three, and the possibility is enough

The one switch of the map (Figure 1) stands at five points of the stack (Figure 2, red), two of them held by firms. The first is their own terms (P), which open or close a service by country and ownership: one provider bars firms whose majority owners sit in regions it does not serve, independent from where the firms operate (Anthropic, 2025). The second is distribution (D), as the owner of a channel through which users reach an assistant can close it to rivals: when Meta changed WhatsApp’s business terms to bar rival AI assistants, Brazil’s competition authority answered with an order and a daily fine, and upheld both (CADE, 2026a, 2026b).

The providers’ home state holds the other three, on chip exports, remote compute and model access (Figure 2). Whatever their aim, their reach is wider: when a U.S. directive on model access closed two U.S. frontier models to foreign nationals in 2026, the provider had “no reliable way to verify nationality in real-time” and suspended both for every user (Anthropic, 2026c). A switch need not be used to deter: tariff wars and interruptions of trade rarely occur, Hirschman wrote, but merely the awareness of their possibility is enough “to shape the policy of the weaker” (Hirschman, 1945, p. 16).

But users benefit from the service: how can a gain be a dependence? Gain and dependence are two aspects of the same phenomenon (Section 2.2): the more users gain from a service they cannot replace, the more a change of terms can cost them, and in time the service might become a necessity in the sense of Adam Smith: “By necessaries I understand not only the commodities which are indispensably necessary for the support of life, but whatever the custom of the country renders it indecent for creditable people, even of the lowest order, to be without. A linen shirt, for example, is, strictly speaking, not a necessary of life… Custom, in the same manner, has rendered leather shoes a necessary of life in England.” (Smith, 1776, Volumes 2, book5, chap.2). Most middle-aged consumers remember when a mobile phone was optional, but has it become, strictly speaking, ‘a necessary of life’? Relying on automated intelligence will likely become one too.

Can a country not simply change its supplier? Any one provider can be replaced while several compete, but the terms for individual accounts are alike at US and Chinese providers (Section 3.1), so the partner that is hard to replace is the providers as a group. Each sits where Hirschman put the country that handles the transit trade, which gains “a twofold influence”, “provided only that its services are indispensable” (Hirschman, 1945, pp. 33–34): it takes in content from the same users to whom it sells.

## 3.3 Who is paid: income is kept upstream, prices fall behind the frontier, and most users pay in data and attention

### 3.3.1 Income upstream, lower prices downstream

Of the two destinations that Singer (1950) named for the gains of technical progress (Section 2.1), the upstream layers (chips and compute) show the first, rising incomes, and the downstream layers (models and data) the second, lower prices. The payment passes down the stack (Figure 2, golden) to extremely concentrated layers: one firm supplies the lithography machines for the most advanced chips, one foundry (a firm that manufactures chips designed by others) takes 72.5% of foundry revenue, and three firms make high-bandwidth memory (Counterpoint, 2026; Narechania & Sitaraman, 2024; TrendForce, 2026). Operating margins at Nvidia, SK hynix and TSMC are roughly 60 to 80% (NVIDIA, 2026; SK hynix, 2026; TSMC, 2026). At the model layer, the income is still expected: the only filed accounts of a US frontier laboratory show an operating loss of 176% of revenue in 2025 and 3.8% in the first nine months of 2026 (Anthropic, 2026d), yet its listing valued the firm at about US$1.5 trillion (Associated Press, 2026), some 45

times the revenue of those nine months. Rents, kept upstream and expected at the model layer, finance the frontier.

Behind the frontier, the gains are passed on. Each level of capability meets close substitutes from several suppliers within months to about two years of its debut, and the price of a fixed capability falls five- to tenfold a year or more: the cost per million tokens fell from US$20 in November 2022 to US$0.07 two years later (Appenzeller, 2024; Cottier et al., 2025; Emberson & Roodman, 2026; Gundlach et al., 2026; Stanford HAI, 2025). Yet the progress that lowers prices constantly re-opens the divide in relative terms, as the running belt of the ‘red queen’ effect (Barnett & Hansen, 1996) runs ever faster. At the frontier itself, the seller decides how much to pass on.

### 3.3.2 What users pay

During the first years of the AI revolution, most users pay no money. OpenAI reported more than 900 million weekly users of ChatGPT and over 50 million subscribers in 2026, so roughly 94% paid no subscription (OpenAI, 2026c), and India had 16% of the world’s downloads of AI apps in 2025 and less than 1% of their in-app revenue (Gupta, 2026). The digital divide in accounts is therefore the kind that closes: objects spread down the income pyramid by their unit price (Fajnzylber, 1990), here zero in money. The same logic is well known from the longstanding digital divide of telecommunications, where “subscriptions follow populations, while bandwidth follows income” (Hilbert, 2016, p. 576), so what stays open is depth: how much capability an account delivers, and who learns from its use. Figure 3 shows the price of depth: a paid plan costs about two days of minimum-wage work in the median low- or middle-income country, against less than three hours in the United States.

Those who pay no money pay in three other ways: in data, since their use trains the models (Section 3.1); in attention, as on social media, since ChatGPT’s plan with no money price and its cheapest paid plan carry ads matched to “the topic of your conversation, your past chats” (OpenAI, 2026b, 2026d); and in psychological processes, as the traces of use reach down to subconscious patterns (Hilbert, 2025; OpenAI, 2026a): “self-disclosure is both integral to intimacy and the primary input for data-based business models” (Hilbert et al., 2025). This extends the social media business model of selling behavioral data (Zuboff, 2019) to deeply seated psychological patterns. Sold, such data fetch a price: Google paid US$10 million for the data of the bankrupt Spirit Airlines to train its AI models (Brittain, 2026). Unfortunately, what users pay in use is unmeasured, and only its advertising part can be projected (SI, S3.3).

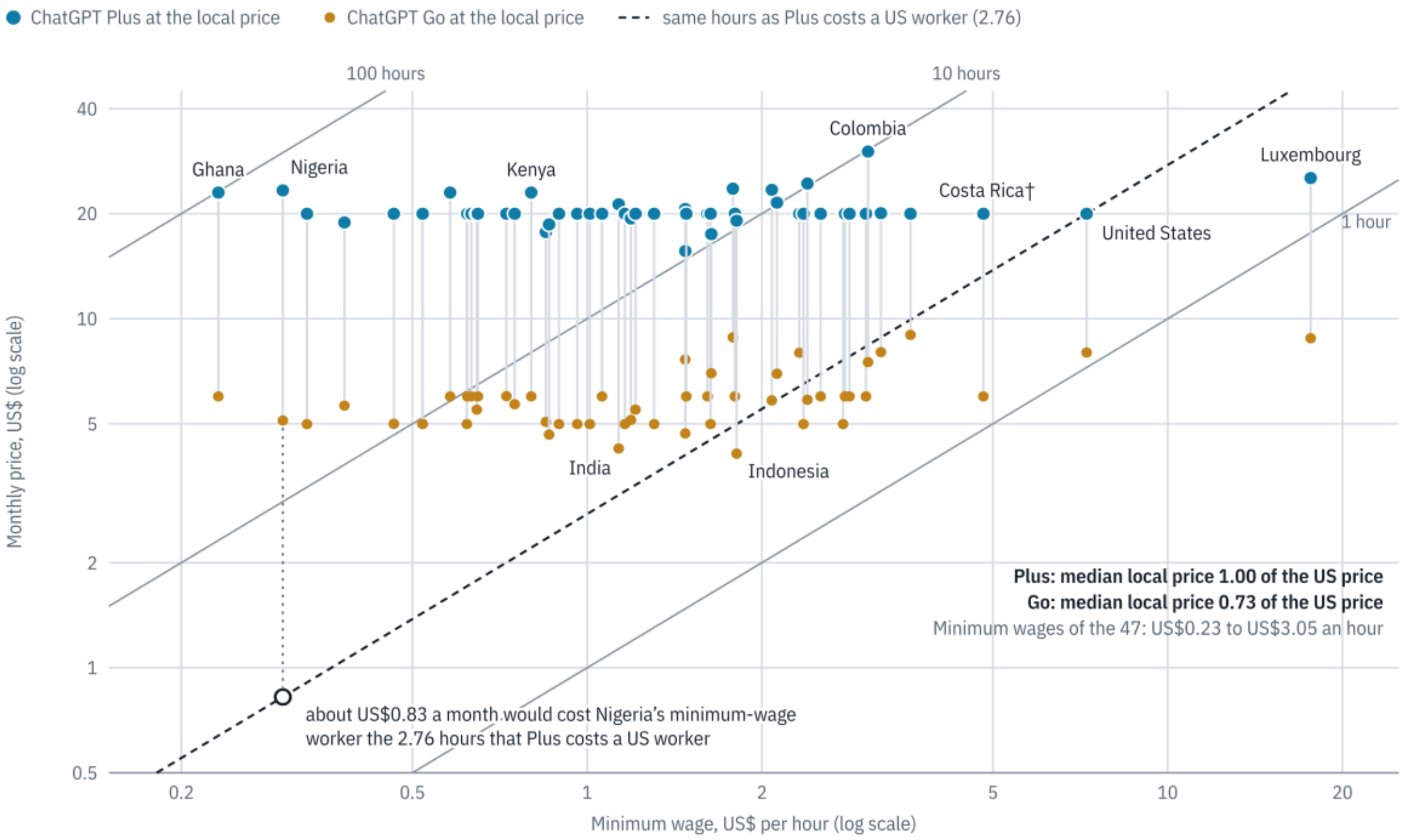

**Figure 3. The plan costs about US$20 in most countries while minimum wages differ more than tenfold, so the hours rise as wages fall, and the cheaper plan lowers the price without closing the gap.** Based on Ahn’s ‘intelligence hour’ data (Ahn, 2026), each country appears twice: ChatGPT Plus (larger dot) and ChatGPT Go, the lowest paid plan (smaller dot), at the local App Store price in US dollars, against the hourly minimum wage, for 50 developing countries, the United States and Luxembourg, November 2026 ((Apple Store, 2026); minimum wages from the national sources in SI, Data S2). Both scales are logarithmic. The diagonals join points of equal hours of work, 1, 10 and 100 hours (Ahn, 2026). On the dashed diagonal a plan costs the 2.76 hours that Plus costs a US worker at the federal minimum wage (U.S. Department of Labor, 2026). No developing country’s Plus price reaches it: the median of the 47 low- and middle-income countries is 17.6 hours at a flat US$20, and Go, though discounted, costs a median 4.4 hours in the 50 countries (SI, Data S2). Because the gap mirrors wages, the figure describes affordability and is not a test of the thesis on the terms of trade. Visualization through Python based on a csv file, with Claude Fable.

### 3.3.3 Building on a rented model

Can a country rent the model and keep the income from what it builds on it? Where imitation is easy, as behind the frontier, “the profits from innovation may accrue to the owners of certain complementary assets” (Teece, 1986), and the scarce complement is the customer: the Uber driver of the introduction owns the car, but the platform owns the knowledge about how to access the customer. The model providers hold that position, selling straight to consumers and shipping their own tools to firms (SI, S3.3). Besides, Prebisch’s condition was to import what “can be paid for by means of exports” or, for capital goods, by foreign investment (Prebisch, 1950, p. 58). In contrary to a machine, paid for once, a rented model costs foreign exchange with every use and competes with the routine cognitive exports that could pay for it (Section 2.3; SI, S2.3). Whether applications on rented models earn or save the foreign exchange they cost remains to be estimated (Section 5.3).

## 3.4 The result is passive dependence: AI colonialism without force, and not only in developing countries

What should the default be called? The debate calls it AI colonialism (Hao, 2022) and, for data, data colonialism (Couldry & Mejias, 2019). Held against the features of the colonial relation, the presented evidence fits its division of labor (inputs taken at no price, processing in the center, terms set outside) but not territory, force, or trade monopoly, and a drain of surplus is unmeasured (SI, Table S5).

Nobody conquers, and naturally nobody is compelled to use it, so if this is colonialism of local knowledge, it is without force. Dependence without force has a lineage: Hirschman wrote that “Under modern conditions subtler methods must be devised in order to arrive at similar results” (1945, p. 30), and Toye and Toye reconstruct Singer’s question of 1950 as whether the market would now bring about by itself the division of labor once “enforced militarily and politically” (Toye & Toye, 2003, p. 448). The subtler method of the AI paradigm is a license. The resulting default is passive dependence: a country imports intelligence under a license and takes its terms as offered. “Licensed” names its instrument and “passive” its degree (Section 2.4).

Singer’s verdict in 1950 was that the industrial countries had “the best of both worlds” and the others “the worst of both worlds” (Singer, 1950, p. 479). The firms of the AI center gain twice again, as sellers whose income is kept and as users of inputs that carry no price. But the other side is no longer the underdeveloped countries alone: users in rich countries supply the same inputs on similar terms, and at the model layer Japan and the European Union also buy on terms set abroad, although they count with the financial capacity (still) to enforce rules on their data.

What sets developing countries apart inside the AI periphery is a matter of degree, term by term. On who learns, enforcement is notoriously weaker: data protection laws exist in 73% of developing countries, in comparison to 98% of advanced economies, and “where such laws exist, they are rarely enforced” (World Bank, 2026, p. 212). Nor is there a domestic firm to convert the data: among the areas that the AI Index charts, the notable models of 2025 came from no developing country other than China (Stanford HAI, 2026). On who may withdraw, the switches are the same for all; what differs is what a country can set against a stoppage (Section 2.4). On who is paid, the payment is mostly in data, attention, and psychological patterns, and almost none of the rents kept upstream comes back, to owners or to a tax base: excluding China, no firm from a developing country is a leading supplier of chips, cloud or models (SI, Table S6), and in 2025 the G7 agreed on a system that “would fully exclude U.S. parented groups” from two rules of the global minimum tax (U.S. Department of the Treasury, 2025).

# 4. What the AI periphery can do: hold, bargain, or make

Figure 4 returns to the map of Figure 1 and suggests what a country in the AI periphery can do about the default. The starting point is that decreasing levels of dependence entail increasing decision-making capacity, which can be achieved at certain “points of rupture” of the dependency (UN ECLAC, 2026a, Section F, diagram 7, page 18). Three routes lead away from renting the intelligence service, each with a precedent in development policy: importing the product (hold), negotiating the terms of use (bargain), and import substitution and export (make). Each answers one of the three terms of use, touches the other two merely tangentially, and starts where Figure 2 marks it: holding at the thin red arrow of the copy, bargaining at the pale switches on the data and payment that the periphery sends, and making at the layers of the stack. Acting together with other countries, or buying from diverse suppliers, US and Chinese, is a way of pursuing a route, not a route of its own.

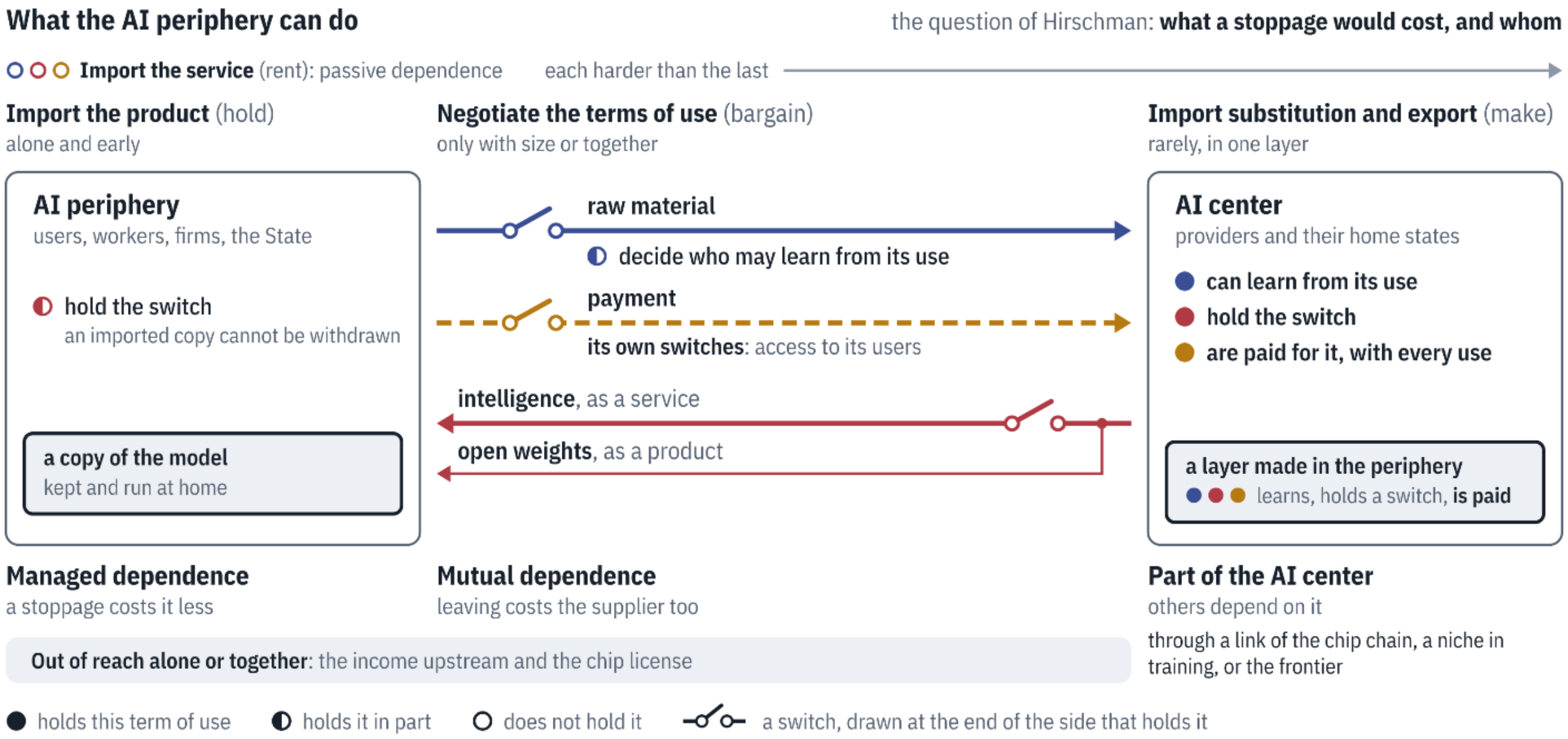

**Figure 4. Each route away from importing the intelligence service as offered answers one term of use and reaches, at its furthest, one degree of dependence: importing the product manages it, negotiating the terms of use with market size or joint action makes it mutual, and import substitution with export brings a country into the AI center, in one layer.** The map of Figure 1, read from left to right in three columns, each headed by one route and ordered by difficulty. After each route stands the short verb that the text uses for it: rent, hold, bargain and make. The start is the first route: importing the service as offered (Figure 1), with none of the three terms held, is passive dependence. Left, in the periphery’s own box: a model released as open-weights[1] (thin arrow) is a product and does not pass the center’s switch, so a country that keeps a copy holds the switch in part, for that copy and not for the next release; a stoppage would cost it less, and the dependence is managed. Middle, at the periphery’s end of the two arrows that it sends: with a large market or jointly, a country can condition access to its users and so decide in part who may learn from its use; leaving would cost the supplier too, and the dependence becomes mutual. Right, in the center’s box: in the one layer where a country exports what it makes, it learns, holds a switch and is paid, and others depend on it. Alone or together, the income upstream and the chip license stay out of reach. Visualization through Python with Claude Fable.

## 4.1 Alone or together, the income upstream and the chip license stay out of reach

The most ambitious and difficult strategy would be to take a place upstream, in chips and memory, where the income is kept (Section 3.3), and so bind the states that issue chip licenses (Figure 2, V1). Outside the United States and China, such a place is held above all by three economies, each in a highly concentrated link of the chain (SI, Table S6): Taiwan with the leading foundry, the Netherlands with the only maker of lithography machines for the most advanced chips, and South Korea with two of the three makers of high-bandwidth memory. Are they part of the AI periphery or of the AI center?

Prebisch (1950) already wrote of “the great industrial centres” in the plural (p. 1), with one “principal cyclical centre” among them (p. 15), and considered a country that would have “left the periphery and become a cyclical centre” (p. 50). Wallerstein (2004), whose well-known world-systems analysis took up Prebisch’s categories, held that it is “the production processes and not the states” that are core-like or peripheral, the core-like being the “relatively monopolized” ones (p. 18), and called those in-between “semiperipheral” (p. 28). In the layers of Figure 2, a place in the chip layer brings that layer’s income, but neither control of compute, data or models, nor even the license: jurisdiction over chip exports is concentrated in one state (SI, S4.1), so that among the centers of the chip chain one remains, in Prebisch’s word, the “principal”. So while chip manufacturing provides income, the same economies still import intelligence on terms set abroad (Section 2.4), under “dependence stemming from heavy reliance on global AI models” (MSIT, 2026b), much like Japan and the European Union as a whole (Section 3.4; SI, Table S5).

Could the periphery gain leverage from what else it supplies? The three lower pale switches of Figure 2 stand on its minerals, its territory and energy for data centers, and its assembly and testing of chips; the one relaxed control on record was obtained this way, by China with rare earths in 2025 (SI, S4.1). Cardoso (1977, p. 20) cautioned that the model of dependent-associated development “is not generalizeable to all the periphery”, and nowadays, too, the prospects are highly case-dependent, hinging on market size and scale, engineering demands, and the conditions of international cooperation or closure (SI, Table S11; Section 5).

## 4.2 Importing the product (hold) answers who may withdraw: dependence becomes managed

Importing the product has the most direct precedent: the machine of 1950 (Section 2.2). Some developers release a model’s weights in form of a file that anyone can download, keep, adapt and run on their own computers (open weights).[1] The model then arrives as a product, not a service (the thin red arrow of Figures 2 and 4), and like the machine it stays with its buyer, who can learn from running it: the technique is again at the disposal of those who can assimilate it, as in Prebisch’s second objection (Section 2.1). What a country holds is a stock that ages but cannot be withdrawn. It ages slowly: since January 2026 the best open models have trailed the best closed ones by “an average of four months” on one index of capability (Edwards & Emberson, 2026), and by more in African languages (SI, S4.2). And it stays: the most permissive licenses, the Apache Licenses, are “perpetual” and “irrevocable” (ASF, 2004), so a developer can stop publishing a model but cannot cancel the rights of those who hold it.

Holding is also where the conversion of data into knowledge can become the periphery’s own. Hirschman (1968, pp. 8–9) saw import substitution begin with plants that gave “last touches” to imported inputs; the counterpart here is adaptation, which consists in continuing the training of an imported open model on local data (Mann & Hilbert, 2020), for sums a public agency can pay. LatamGPT, promoted by Chile’s national center for AI, adapted an open model of Meta with “data from 20 countries” (LatamGPT, 2026) and was launched in February 2026 on “funding of $550,000” (de Santos, 2026), or roughly US$3 million by another count (SI, S4.2). This is import substitution in its selective form: the layers where learning stays (data, evaluation and adaptation) are made at home, and the base model and chips are imported. The aspiration is “a comprehensive technological public good… [which] also encompasses the generation of enabling and complementary capabilities” (CenIA, 2026).

As practiced, however, most holding is importing the service at a lower price. An open model can be bought by the token from a host abroad, run on rented chips, or run on computers that the country itself owns. Only this last one removes the foreign service relation, but it is seldom the cheaper one and can be risky, as it requires not only the chips but the means to run them, including complementary services such as up-to-date cybersecurity. Cybersecurity, which has become an AI-AI arms race, is an important (and expensive) part of digital sovereignty (Belli & Jiang, 2024). Evidence suggests that a rented server beats a commercial host of the same model only at large scale and continuous full use (SI, Table S7), and such spending is quickly questioned if, as in India, officials see “not enough uptake” of the expensive GPU chips (Tulsian, 2026). Running one’s own copy is thus often considered an option for control, not necessarily for cost, nor for data security, given continuously changing cyberthreats. Even national projects rent: the first version of LatamGPT was developed on a US cloud (de Santos, 2026).

[1] Open weights and open source, are often confused: with open weights (e.g., Llama, Qwen, DeepSeek), only the trained parameters are published (think about a spreadsheet with numbers between 0 and 1 that ‘openly’ define the ‘weights’ of the transitions between the neurons in the neural net), so the model can be run, fine-tuned or distilled but not rebuilt; with open source in the full sense, the whole recipe is published (weights, training data, training code and curation pipeline), so the model can be reproduced, modified and understood, as with Ai2's Olmo 3.

Yet holding lowers what a stoppage would cost: when two closed models were suspended in 2026 (Section 3.2), copies already held kept running (SI, S4.2). Notwithstanding, the dependence moves to technological progress and the next release, decided in the AI center: the share of notable new models that are open[1] fell “from a peak of 56 percent in 2020 to about 40 percent by 2025”, and “The window for open, competitive AI could close” (World Bank, 2026, pp. 65, 77). A Brazilian builder of AI models asks “When Chinese companies stop publishing open-weights models…, what will we do?” (Nogueira, 2026).

At its furthest, this route therefore reaches managed dependence (Section 2.4): the country holds the switch for its copy, yet “fine-tuning an open model is almost always cheaper, but it leaves us dependent” (own translation, from Laitz, 2026). It suits uses that need cheap scale (for example, an AI version of free public libraries or cybercafes) and benefit from continuity more than from the newest model (such as the monsoon forecasts of Section 1.1). Shared access served Latin America in its earlier digital divide: in 2007 and 2008, most Internet users in Peru, Ecuador, Mexico and El Salvador went online in cybercafes, community centers or libraries (Hilbert, 2011; Maeso & Hilbert, 2006).

## 4.3 Negotiating the terms of use (bargain) answers who learns: dependence becomes mutual

Beyond the vertical mutual dependence of the hardware layers (Section 4.1), horizontal bargaining in the downstream data, model and application layers would write the terms of use of the imported service into the country’s own law, purchase rules and contracts. A precedent is Decision 24 of the Andean Group, which in 1970 put the terms of imported technology into the periphery’s own law: every such contract needed approval, and clauses that obliged the buyer to hand its improvements back to the supplier were refused (Andean Group, 1970). These approvals addressed the question ‘who learns’ (Section 3.1), but by themselves built no capability, as in practice opportunities for learning by doing were “consistently missed” (Mytelka, 1978, p. 101), and by 1991 they had been relaxed to compete for investment (SI, S4.3). Today the standard terms are reversed: by default, improvements are handed back to the supplier, under the terms of service accepted by millions of users.

A rule can move this default where it conditions a provider’s access to the country’s users. In July 2024, Brazil’s data protection authority suspended Meta’s new policy of training its AI on Brazilians’ personal data, and in August let the training resume on conditions, among them a notice to users and a form on which users and non-users can object (ANPD, 2024a, 2024b). Market pressure can also change defaults: Google’s Gemini first made users choose between having their personal data used for training and receiving no personalization (Google Support, 2025, 2026a), which was changed in November 2026 (Google Support, 2026b). Unfortunately, others were less successful. In Australia, Meta had used adult users’ public posts back to 2007 and offered them no way to object, because it “has not been required to do so under privacy law” (Evans, 2024). After Nigeria fined Meta millions of dollars (Ede, 2026; Ijagwu, 2025), the firm said that it “might withdraw from the Nigerian market” (World Bank, 2026, p. 325), and no payment is reported (SI, S4.3).

It turns out that the line between protected and unprotected users is drawn by jurisdiction and market: it follows enforced law and perhaps market scale (Facebook alone counted with over 100 million users in Brazil (ANPD, 2024a)), but not income, as the users of a rich country got less than those of a middle-income country whose authority acted. This suggests a mutual dependence (Figure 4, middle column). Beyond these few cases, bargaining has hardly begun at the time of writing: no country’s laws are known to give all its citizens the protection that providers reserve for business accounts (Section 3.1), and agreements between governments and providers are silent on these issues (SI, Table S8).

## 4.4 Import substitution and export (make) answer who is paid: joining the AI center

### 4.4.1 Support aimed at learning

The third route is the oldest answer of development economics: make at home what is imported. Prebisch saw import substitution industrialization as “the only means by which the Latin-American countries may fully obtain the advantages of technical progress” (Prebisch, 1950, p. 16). Newer historical evidence looks favorably on such structuralist protection (Chang, 2002b; Juhász, 2018), as most developed countries “had used aggressive infant-industry promotion policies in the early stages of their development” themselves (Chang, 2002a, p. 90), while others, such as South Korea, used cheap credit and export markets as protection rather than tariffs (Lane, 2025). The decisive challenge of protecting nascent industries is free-riding: a tariff protects every local firm, both those that bear the cost of learning and rivals that do not, which “tends merely to encourage socially inefficient production” (Baldwin, 1969, p. 298). The long-established remedy is “a direct subsidy devoted to knowledge acquisition” (1969, p. 304). Likewise, giving undergraduates a week off invites more free-riding than rewarding learning directly, for example with extra credit for personal study notes.

Protective support should therefore be selective, temporary, and aimed at learning directly, which blanket tariffs can miss (SI, S4.4). Every attempt at import substitution on record takes this lesson seriously: none works with blanket protection of the home market (SI, Table S9). But while nascent industries once had room to breathe because the more advanced import was “firmly and effectively shut out by controls” (Hirschman, 1968, p. 11), today’s local makers compete in the open market with a better import, often offered at no money price (Section 3.3).

This is a huge challenge, because going beyond holding pre-trained open-weight models[1] (Section 4.2) means aiming at a “domestically designed and pre-trained model developed from scratch”, not a “model derived through fine-tuning overseas AI models”, which would depend on the license of its foreign base (MSIT, 2026b). However, “the cost of training a model from scratch is in the range of hundreds of millions to billions of dollars” (Nogueira, 2026); one study puts the hardware and energy for a single training run in Brazil or Mexico at US$8 to 32 million (Malagon et al., 2025). Of the 20 cases in SI (Table S9), roughly half adapt a foreign model and about a quarter train their own, most of them small.

### 4.4.2 Subsidies in Korea and China

In a Korean program (MSIT, 2025, 2026a, 2026b), the State pays for the inputs of learning with “support for GPUs, data, and talent”, less than US$4 per resident, prepares a first market (at least half of a State-paid service for all citizens must run on home-made models), obligates recipients to present open-source policies so that their models “can also be used commercially by other companies”, and continuously tests who learns, removing free riders. China subsidized learning more cheaply, with government data: firms that received data-rich government contracts went on to develop more commercial AI software than those that did not (Beraja et al., 2023). Using public services as a subsidy is promising, as the funds are spent in any case, but has to be handled carefully where institutions are weak: of the public-sector AI systems on record in Latin America, more than half serve law enforcement (SI, S4.4), and such use risks slipping into an Orwellian “new aristocracy” of technicians and professional politicians, “shaped and brought together by the barren world of monopoly industry and centralized government” (Orwell, 1948, Chapter 9).

### 4.4.3 Home market first, export after

The local market allows to learn, but a sustainable seat in the AI center depends on the ability to export: in the layer where other countries use what a country makes, it learns from their use, holds a switch and is paid (Figure 4, right column). The import substitution of the past was accused of failing at this step, through a “seemingly congenital inability to move into export markets” (Hirschman, 1968, p. 13). The closest precedent of a digital layer made in the periphery and exported lies outside AI, in payment systems, and it confirms the order: import substitution first, export after. Brazil’s central bank built Pix as a public system for the home market, where it carried almost 80 billion transactions in 2025 (Banco Central do Brasil, 2026), and India’s Unified Payments Interface (UPI), also built for the home market (Belli, 2024), has since been taken abroad by its operator’s international arm, which agreed with Peru’s central bank to deploy “a UPI-like real-time payments system” (NPCI, 2024).

## 4.5 The three routes have only just begun and are complements

In these early years, few economies hold a place in the chip chain (Section 4.1), and the three routes downstream have only just begun: nearly all cases on record started in 2023 or later (SI, Table S9), and each economy will have to weigh the routes against its own conditions. The cases already show that each route depends on what the others provide. A rule needs a fallback, as a provider can answer it with the threat of leaving the market (Section 4.3), and a copy held on the country’s own computers is such a fallback (Section 4.2); only such weights insure against a switch of the providers’ home state (Section 3.2), the coercion through the central nodes of a network of so-called “weaponized interdependence” (Farrell & Newman, 2019). Held and home-made models need users and data, which the State’s purchases and rules (Section 4.4) and regional cooperation that enlarges the market can give them, and making begins with adapting a held copy. Summing up, the routes are complements, to be assessed as a mix (Section 5).

# 5. Discussion and conclusions: sovereignty over an intelligent machine is the capacity to choose

## 5.1 The mix starts with moves that every country can make alone and early

The first test of any mix is that no move slows the spread of AI use into the most diverse areas of application: “The most important determinant of future AI impacts will be the pace of AI adoption” (World Bank, 2026, p. 135). The second is timing, since use has started before capacity is built: with 9% of the world’s inhabitants, 7% of its GDP, and 1% of global AI investment, Latin America has 15% of paid AI subscriptions, and up to 50% of firms have already adopted AI in some countries (CEPAL & CenIA, 2026), while the first “experimental application” of LatamGPT was launched to “simulate conversations that real users might have with future versions of LatamGPT” (CenIA, 2026). With the machine of 1950, time worked for the buyer, who learned while running it; with a rented model it works for the provider, as know-how leaves in the act of use and cannot be recalled once in the weights (Section 3.1), and as custom might turn the service into a necessity (Section 3.2). Table 1 therefore orders the moves by their reach.

**Table 1. Every country can make the first moves on all three terms of use alone and early; mutual dependence needs market size or joint action, and a place in the AI center is reached rarely, by export in one layer.** Rows: the three terms of use, each with the route that answers it (Figure 4). Columns: the moves by their reach, in the sequence in which a country can take them, with what no route reaches in the last (Sections 3.1 and 4.1). Moves made alone manage the dependence, those that need market size or joint action can make it mutual, and export makes a country part of the AI center in that layer (Section 2.4). The table is schematic; the moves by type of country are in the SI (Table S11).

| Term of use and the route that answers it | Alone and early | With market size or together | By export, in one layer | Out of reach |
| --- | --- | --- | --- | --- |
| Who learns: negotiate the terms of use (bargain) | Terms on training in the State’s own contracts, published | Conditions on the providers’ access to users, in law or in public digital infrastructure | Learning from the use of others | What the models have already learned |
| Who may withdraw: import the product (hold) | Copies of open models as a tested fallback; portable data and context | The copies on computers that the country owns or shares | A switch of its own | The license of existing hardware designs (chips, data centers, etc.) |
| Who is paid: import substitution and export (make) | A held model adapted to local records; use and payments measured | A first market for held and home-made models in the State’s purchases | Payment from users abroad | The income kept upstream in hardware layers |

Alone and early, independent from the size of its market, every economy has the possibility to keep copies of open models, update them while they are still published, as a tested fallback, and adapt them to local records (Section 4.2). It can fix in its own contracts, which it can publish, who may train on the State’s data, and it can measure its use and payments (Section 5.3). Where users cannot pay for depth (Figure 3), a universal access program can buy it for shared use on the State’s terms, as payphone programs did between 1995 and 2000, when Chile, Colombia, Guatemala and Peru reached 19,492 rural localities by tendering subsidies to the bidders that asked for the least (Wellenius et al., 2004). Such moves turn passive into managed dependence (Section 2.4), and delay makes them dearer, as leaving a provider costs more the more organizational data its systems have absorbed (Arthur, 1994; David, 1985).

With market size, or scale through international alliances, a State can also condition the providers’ access to its users, as Brazil’s authority did for training (Section 4.3), which can make the dependence mutual, and give held and home-made models a first market (Section 4.4). At the same time, rules fail where they are not enforced (Brinks et al., 2019), and here the technology itself might help, because algorithms are institutions (Section 1.2). Noncompliance comes from a decision not to enforce or from an incapacity to enforce (Brinks et al., 2019), and code lowers the cost of the second, though not of the first: a rule written into an infrastructure that the State operates becomes a condition of access, as in Brazil’s Pix, where the central bank “operates the system and it sets the overall rulebook” (Duarte et al., 2022, p. 5). Where AI agents and their harness come to pass through such infrastructures of identity and payment, their operator can write terms that providers now set alone.

How far a country gets depends on its size and institutions (Section 4.1): every type of country can hold and bargain, the small can gain size exclusively through a joint enforcer, which does not exist yet, and a base model trained from scratch is a choice for the large alone (SI, Table S11). The mix also carries a risk of its own, as the data and switches it brings home rest with the State (Section 4.4), so a rule that limits the purposes of their use and an independent auditor other than their custodian are recommended (SI, S5.1).

## 5.2 A speculation: does ‘the one who rules AI’ need to be a nation state?

Russia’s president notoriously said of AI in 2017 that “the one who becomes the leader in this sphere will be the ruler of the world” (AP, 2017). The sentence is usually read as a race between nations, but who says that “the one” will be a nation state? For now, providers hold the AI center together with their home states, and when a home state used its switch, the provider complied (Section 3.2). Three developments suggest, however, that this balance could shift: among the providers, control can be personal and has no term of office, as Meta’s founder holds “approximately 60.6% voting power” (Meta Platforms, Inc., 2026); the fortunes of technology billionaires tripled between 2015 and 2024 (UBS Global, 2024), with the top-10 digital entrepreneurs amassing $2.6 trillion of personal wealth in 2026 (Forbes, 2026), more than the GDP of Brazil and a third of that of all Latin America and the Caribbean (up from 7% in 2015); and the home state has itself become a shareholder at the chip layer, with 9.9% of Intel (Intel, 2025).

If such developments continue, the outcome is open: the state could reassert itself, as in China, where the listing of Ant Group was suspended in 2020 after regulators had summoned its controller (Shanghai Stock Exchange, 2020); private wealth could come to dominate the political agenda, which until now is incipient (Elon Musk’s record $750M campaign donations in the 2024-2026 election cycles barely represent $7.5 of every $10,000 he has (Forbes, 2026)); the balance could shift toward the owners, wherever their runaway intelligence service becomes indispensable to their own state; or the two could fuse into Orwell’s “new aristocracy” (Section 4.4). In the last three cases, “AI center” would name positions that cut across countries, as structural accounts of dependence proposed half a century ago: Galtung (1971) placed a center and a periphery inside each nation, but for Sunkel the core had become transnational, with peripheries in both developed and underdeveloped economies (Sunkel, 1974). Most citizens of the center’s own countries would then stand close to the AI periphery on who learns (Section 3.4) and who is paid, as in the United States the poorer half of households holds 0.6% of corporate equities and mutual fund shares and the top 1% holds 51% (FRED, 2026); on who may withdraw, their vote and courts would still set them apart. The periphery’s counterpart in bargaining could then be an owner as much as a government, bound, like any provider, by a

market costly to lose (Section 4.3). None of this is a forecast, as Orwell (1946) himself warned against extending the trends of the moment: “Whoever is winning at the moment will always seem to be invincible”.

## 5.3 Three propositions can fail, and the terms of use still lack their account

Lall’s (1975) second criterion, proof that such dependence harms development, cannot be met while the loss is unmeasured (Section 2.4). In the meantime, three propositions can be tested, one per term, each refutable by an observation. On who learns, the terms follow enforced law, and perhaps market size, not income (Section 4.3), which fails if protected terms reach the users of a developing country without an act of its authorities. On who may withdraw, the switch stays unilateral, which fails if providers or their home states bind themselves to continuity of supply in a form that an importing State can enforce. On who is paid, use at no money price is a phase of market entry, with firms “operating below cost to gain market share” (World Bank, 2026, p. 173), which fails if such users keep their access and terms once the providers no longer run at a loss.

The terms of trade could be read from price series; the terms of use still lack their account. No national account records the data that leave (Section 2.3), and the balance of payments does not separate payments for AI services from other computer services (SI, Table S12). The question if applications on rented models earn or save the foreign exchange they cost (Section 3.3) can therefore be answered only once such payments are reported apart and set against the exports and import savings that AI enables. Of eight indicators that would track the mix, one has a measured value (the hours of minimum-wage work of Figure 3), and four more would fit into one module of an existing household and enterprise survey (SI, Table S13). The review is also limited by its object: the record of the routes is a few years old (Section 4.5), and the evidence about exporting comes so far from payment systems (Section 4.4).

## 5.4 Intelligence is a great servant but a terrible master, and the terms of its use decide which

What, then, is sovereignty in a highly interdependent world (Section 1.1)? Uruguay’s much-celebrated ‘energy-independence’ imports nearly every machine behind its electricity, but keeps the decisions over them at home: the State orders the tenders, its utility signs the contracts, and national bodies forecast and dispatch the output (Contreras Lisperguer et al., 2021). The machine of 1950, of course, allowed the same division. A rented model on digital rails does not, because the imported part is the one that sees and decides, by rules written abroad: a country that rents a model rents an institution with it (Section 1.2). What it can still decide is the terms of its use.

Going without the intelligence is not an option in the AI age, and the saying in this section’s heading assumes as much: it was said of water and fire, of money and of the mind already long before artificial intelligence (SI, S5.4), of things that nobody does without and that serve as long as they are kept in their place. For an imported intelligence, that place is set by the terms of its use. To take them as offered is to remain among Sen’s “passive recipients of the benefits” of what others have designed (2000, p. 11) (Section 2.4), even where the service is good and comes at no money price.

The alternative is to choose, and choice is the essence of the theory on which the digital age was built: the “significant aspect is that the actual message is one selected from a set of possible messages” (Shannon, 1948, p. 379), i.e., information is “a measure of one’s freedom of choice when one selects a message” (Weaver, 1949, p. 9). In line with the very information paradigm, sovereignty over an intelligent machine is the capacity to choose: how it serves, who learns from its use, who may withdraw it, and who is paid.

## 5.5 The four encounters in the making

The engineer’s notes stay out of training only if he chooses to turn the setting off, pays for a business account, or lives under a law his country enforces. The taxi driver’s autonomy depends on domestic data rules, labor rights, and levels of competition. The Director is surely right that the intelligence is worth having, which is why the mix must not slow its use, and Uruguay can still rightly claim to be energy independent, despite the fact it exclusively depends on a handful of private companies for the hardware. In an ever more interdependent world, where the most valuable services (including intelligence that automates knowledge creation) cross borders on digital rails without stopping, the development routes are barely explored, and every country can make the first moves. What might not last is the freedom to choose, as use becomes a necessity and its terms harder to refuse. The facts and the technology will date. The map, the stack, and the three terms of use should outlast them, as they return to the very same old questions already asked by Hirschman, Prebisch, Singer, Fajnzylber and Cardoso, which, when applied to machines that learn from their users, come down to asking what the periphery’s use teaches, to whom, and on whose terms.

## Declaration of generative AI and AI-assisted technologies

During the preparation of this work, the author used Claude Fable and Opus to assist with data-cleaning and visualization scripts, brainstorming and drafting of ideas, adversarial audits and fact-checks, and improving readability and language, and their Research versions for the identification of facts and sources, as well as the Deep Research agents from ChatGPT, Gemini, Grok, Perplexity and DeepSeek, whose results the author reviewed and evaluated. The author selected and added all main sources manually, and takes full responsibility for the content of the published article.

## Declaration of competing interests

No competing interests

## Funding Statement

This research did not receive any specific grant from funding agencies in the public, commercial, or not-for-profit sectors.

## Data availability

The data behind Figures 2 and 3 are listed in the SI.

## Acknowledgements

Many people shaped my thinking on these issues over 25 years; I can name only a few. First and foremost, my mentor Jorge Katz has embodied for me, more than anyone, development thinking, and specifically CEPALino thinking. The audacity to become proactive in development policy I owe to João Carlos Ferraz, my second Director at UN ECLAC, and to the European Commission's @LIS project. I am also thankful to Valeria Jordan, Sebastian Rovira, Miguel Porrúa, and Paula Acosta for continuously involving me and the resulting fruitful ping-pong. Since the early 2000s, I learned from all contributors to eLAC, the Latin American and Caribbean Digital Action Plan (by now in its successful 8th generation!), and from many other regional development networks, including CenIA, RedGEALC, IADB, OEA, ITU, UNCTAD, WSIS, IDRC, RedCLARA, OSILAC, AHCIET/ASIET, EU cooperation, and OECD, among many others.

# Supplementary Information (S.I.)

# Between AI colonialism and intelligence import substitution: the rent, hold, bargain, or make choices of countries in the AI periphery

Martin Hilbert

University of California, Davis; Dpt. of Communication; GG Computer Science; Chair DE Computational Social Science; ORCID 0000-0003-0809-6361; Hilbert@UCDavis.edu

## Reading this supplement

The supplement documents the evidence behind the article in the article’s order. Each part takes the number of the section it serves, with an S in front, so that part S3.1 documents Section 3.1. Sections 2.1, 3.2, 5.2 and 5.5 cite their sources in the text and have no part here. Tables are numbered in the order in which they appear (Tables S1 to S13), and notes are cited by their part, as in (SI, S4.2).

Each part opens with the claim of the article that it documents. Each table states its finding in its title, gives its units in the column heads, and lists its sources.

The review rests on primary documents (filings, terms of service, laws and official statistics) and on the academic literature.

# Table of Contents for S.I.

# Data: the numbers behind Figures 2 and 3

## Data Figure 2. Operating margins rose at every firm with two periods on record, and the model layer ran a loss

The shading of Figure 2 shows the operating margin, operating profit as a percentage of revenue, in chips and memory (L1) and in cloud (L2); the model layer (L4) runs a loss. Data holds the 16 values behind it, for seven firms, and prints them in full below. The file has six columns: layer (the layer of Figure 2), firm, segment, period (as the firm reports it), operating_margin_pct (operating profit divided by revenue, in percent, calculated from the firm’s reported figures where it states no margin) and source.

**Data Figure 2. Operating margins of seven firms in three layers of the stack, 2023 to 2026 (percent of revenue).** Annual and quarterly periods are mixed as labeled. The margins are those of the firms named, not of whole layers.

| Layer | Firm (segment) | Period | Operating margin (%) | Source |
|---|---|---|---|---|
| L1 Chips and memory | SK hynix (memory) | 2023 | -24.0 | Operating loss of 7.73 trillion won on revenue of 32.77 trillion won (SK hynix, 2024) |
| L1 Chips and memory | SK hynix (memory) | 2025 | 49.0 | SK hynix (2026a) |
| L1 Chips and memory | SK hynix (memory) | Third quarter of 2026 | 80.0 | SK hynix (2026b) |
| L1 Chips and memory | Nvidia (accelerators) | Fiscal year to 25 January 2026 | 60.4 | NVIDIA (2026a); my calculation |
| L1 Chips and memory | Nvidia (accelerators) | Quarter to late October 2026 | 66.9 | NVIDIA (2026b); my calculation |
| L1 Chips and memory | TSMC (foundry) | Fourth quarter of 2025 | 54.0 | TSMC (2026a) |
| L1 Chips and memory | TSMC (foundry) | Third quarter of 2026 | 58.7 | TSMC (2026b) |
| L2 Compute | Google Cloud (cloud) | Fourth quarter of 2024 | 17.5 | Alphabet (2026a); my calculation |
| L2 Compute | Google Cloud (cloud) | Fourth quarter of 2025 | 30.1 | Alphabet (2026a); my calculation |
| L2 Compute | Google Cloud (cloud) | Third quarter of 2026 | 36.2 | Alphabet (2026b); my calculation |
| L2 Compute | Amazon Web Services (cloud) | 2025 | 35.4 | Operating income of US$45.6 billion on sales of US$128.7 billion (Amazon, 2026) |
| L2 Compute | CoreWeave (rented GPUs) | 2025 | -0.9 | CoreWeave (2026a) |
| L2 Compute | CoreWeave (rented GPUs) | Third quarter of 2026 | 5.7 | CoreWeave (2026b) |
| L4 Models | Anthropic (models) | 2024 | -772.0 | Anthropic (2026d); my calculation |

| Layer | Firm (segment) | Period | Operating margin (%) | Source |
| --- | --- | --- | --- | --- |
| L4 Models | Anthropic (models) | 2025 | -175.8 | Anthropic (2026d); my calculation |
| L4 Models | Anthropic (models) | January to September 2026 | -3.8 | Anthropic (2026d); my calculation |

*Note*. The upstream values are peaks of a memory and investment cycle: SK hynix moved from a loss of 24% of revenue in 2023 to 80% in the third quarter of 2026. Operating margin leaves out what sits below the operating line: after interest, CoreWeave made a net loss of 19.4% of revenue in the third quarter of 2026 (CoreWeave, 2026b). Anthropic’s figures come from its own filing for a public listing, and the accounts of the other leading model developer are leaked and unaudited, so they are left out. No operating margin is on record for minerals and energy (L0), data (L3) or applications (L5).

## Data Figure 3. A ChatGPT plan costs more hours of minimum-wage work in every developing country

Data S2 holds, for 54 developing countries, the United States and Luxembourg, the minimum wage, the exchange rate, the local App Store prices of ChatGPT Plus and ChatGPT Go, and the hours of minimum-wage work that each price costs, in November 2026. The measure is the hours of work at the minimum wage that a month of a plan costs, after Ahn (2026a). A monthly minimum wage is converted to an hourly one at 173.3 hours a month (40 hours a week, 52 weeks, 12 months), and the price in US dollars is divided by the hourly wage in US dollars. At the US federal minimum wage of US$7.25 an hour, Plus at US$20 costs 2.76 hours (U.S. Department of Labor, 2026).

**Data Figure 3, codebook. The file has 56 rows, one per country, and 56 columns in eleven groups.** Prices were read on the App Store storefront of each country on 18 November 2026 (Apple Store, 2026), exchange rates are those of 17 November 2026, and each minimum wage was read on the date in column wage_read_date.

| Group | Columns | Content and units |
| --- | --- | --- |
| Country | country; iso3; region; wb_income_group; gni_pc_atlas_2025_usd | Name and ISO code; World Bank region and income group (classification for fiscal year 2027); gross national income per person in 2025, Atlas method, US dollars |
| Minimum wage | wage_scope; wage_category; wage_amount_lcu; wage_period; wage_currency; wage_effective; wage_source_url; wage_status; wage_read_date | The national minimum wage, or the category used where there is none, in local currency per period, with its date of effect, the national source read and the date read |
| Wage schedules | sched_low_wage_lcu; sched_low_label; ih_usd20_hours_at_sched_low; sched_high_wage_lcu; sched_high_label; ih_usd20_hours_at_sched_high; sched_period; ih_usd20_hours_official_hourly_rate | For countries whose minimum wage varies by sector or region, the lowest and highest rates and the hours at US$20 at each; hours at an official hourly rate where one exists |
| Exchange rate | fx_lcu_per_usd; fx_date; fx_source; fx_fed_g5_oct2026_avg; ih_usd20_hours_at_fed_g5_oct2026 | Local currency per US dollar on 17 November 2026; for some currencies, the October 2026 average of the Federal Reserve’s series G.5 and the hours at that rate, as a check on a moving exchange rate |

| Group | Columns | Content and units |
| --- | --- | --- |
| Wage in US dollars | wage_usd_per_hour; wage_usd_per_month_norm | Hourly wage and monthly wage at 173.3 hours, US dollars |
| Hours at a flat US$20 | ih_usd20_hours; ih_usd20_hours_48h_week; usd20_pct_of_monthly_min_wage; usd20_pct_of_legal_monthly_min_wage; usd20_pct_of_month_at_26_paid_days | Hours of minimum-wage work for US$20, at 40 and at 48 hours a week; US$20 as a percentage of the monthly minimum wage, also on the legal monthly divisor and on 26 paid days where these apply |
| ChatGPT Plus | plus_list_price; plus_currency; plus_usd; plus_ratio_to_us_list; ih_plus_local_hours | Local list price, its currency and its value in US dollars; ratio to the US list price; hours of minimum-wage work |
| ChatGPT Go | go_list_price; go_currency; go_usd; go_ratio_to_us_list; ih_go_local_hours; go_pct_of_monthly_min_wage | The same for Go, the lowest paid plan, and its price as a percentage of the monthly minimum wage |
| Price source | price_source_url; price_observed | The App Store page read and the date read |
| Income | usd240_pct_of_gni_pc; go_annual_pct_of_gni_pc; plus_local_annual_pct_of_gni_pc; min_wage_annual_norm_to_gni_pc | A year of a plan as a percentage of gross national income per person, and the yearly minimum wage relative to it |
| Use, not used in the article | ms_ai_user_share_h1_2025_pct; ms_ai_user_share_h2_2025_pct; ms_ai_user_share_q1_2026_pct; ilia_ai_web_visits_per_internet_user_apr2025 | Microsoft’s estimates of the share of people aged 15 to 64 who used a generative AI product, from its reports on the diffusion of AI (Microsoft AI Economy Institute, 2026), and visits to AI websites per internet user in April 2025 (CEPAL & CenIA, 2025) |

*Note*. The column notes records, for each country, the choice of wage, changes of exchange-rate regime, and what could not be read.

Figure 3 plots, drawn from 52 rows: 50 developing countries, the United States and Luxembourg. Four developing countries are not plotted: Uganda, Ethiopia and Rwanda have no wage-based figure, and Bangladesh has no App Store storefront, so neither of its plans has a local price. The two medians of the legend of Figure 3 use different rows. The median of 17.6 hours for a flat US$20 (column ih_usd20_hours) is taken over the 47 low- and middle-income countries that have that value, Bangladesh among them. The median of 4.4 hours for Go (column ih_go_local_hours) is taken over the 50 developing countries plotted, among them four high-income countries (Chile, Costa Rica, Panama and Uruguay). No population weights are used.

# S1. Uber keeps about a fifth of the fare by its own account, up to half and more in drivers’ records where it leads, and about a quarter or less where rivals or regulators press (Section 1.1)

Section 1.1 states that of the fare a rider pays, Uber sends up to half North in markets where it dominates and about a quarter where it still competes with incumbents. The two shares are the ends of a spread, not national averages, since Uber publishes no share by country. Table S1 lists the measures on record. The two sides measure different things: drivers’ records include what Uber calls pass-through costs, while Uber’s figures are averages over a country or over the company.

**Table S1. Uber’s share of the fare runs from about a fifth in its own accounts to half and more in drivers’ records, and caps or rivals hold it near a quarter or less in several developing countries.** Share of the fare kept by Uber, in percent, by market, measure and kind of source.

| Market | Share kept by Uber (%) | Measure | Kind of source | Date | Source |
|---|---|---|---|---|---|
| United States | About 20 | Average, net of insurance | Company | 2026 | Uber (2026) |
| All markets | About 21 | “~21% globally” | Company, as quoted | 2026 | Sherman (2026) |
| United Kingdom | Median 25 before dynamic pricing, 29 after; “as high as 50% on some trips” | 1.5 million trips by 258 drivers | Drivers’ records, academic study | 2025 | Binns et al. (2025) |
| United States | About 30 | Average over nearly 500 driver accounts; platforms together, not named | Drivers’ records, advocacy group | 2025 | Rao & Dalal (2025) |
| United States | More than 50 | Three veteran drivers, “illustrative case studies, not a random sample” | Drivers’ records, analyst | 2026 | Sherman (2026) |
| Brazil | About 20 | Average, cars | Company (inferred) | 2025 to 2026 | Uber, at a hearing of the Chamber of Deputies and in an interview with its chief executive, as reported by 55content (2025, 2026) |
| Mexico | 25 | Commission | Drivers’ reports (inferred) | 2022 | Drivers’ accounts in the press (Jabbour, 2022) |
| Argentina | 25 nominal, 30 to 40 in drivers’ accounts | Commission | Company terms and drivers’ reports (inferred) | 2016 to 2026 | Press reports (Calaza, 2016; Horvat, 2019; Política Argentina, 2026) |
| Egypt | At most 22.5 | Service fee for UberX, a condition of the merger of Uber and Careem | Competition regulator (inferred) | From December 2019 | Merger conditions, as reported by Alaa El-Din (2019) |
| Kenya | At most 18 | Commission cap; Uber cut its commission from 25% and raised its booking fee from 4% to 11% of the trip, by drivers’ account; a court paused the cap in September 2026 | Regulator and court (inferred) | 2022 to 2026 | Press reports (Mbabazi, 2022; Nation Africa, n.d.; Techweez, 2026) |

*Note*. In Brazil, Uber also gives about 25% on its blog (as quoted by Silva, 2025), and a pass with no service fee per trip replaced the commission for motorcycles in all cities and for cars in the 31 areas that its blog listed in November 2026 (Uber Brasil, 2026), after a test in 12 cities from 25 May 2026 (Lima Neto, 2026); Argentina followed in some cities from July 2026 (Uber Argentina, 2026), and Colombia in a pilot by November 2026 (Uber Colombia, 2026).

## S2.2. No school of catching up objects to keeping the import open and learning from its use, and the schools divide over how far ahead to aim (Section 2.2)

Section 2.2 states that every later school of catching up kept the premise of 1950, that the buyer learns from running the imported machine, and that the schools dispute how far ahead of its comparative advantage a country should aim while none objects to keeping the import open and learning from its use. Table S2 is the map behind that statement. Its rows are five stylized options for a country that imports a technology it does not make, and its columns are six schools of thought, with a last column on what the evaluations show. “Silent” means that the texts read take no position on the option; it does not mean that they reject it. The names of the schools and of the options, and every cell, are my stylized reading of the texts listed under the table, and none of these texts is about AI. What the schools share is that the user, not the maker, does the learning. That learning comes easily with the imported machine is stated as an assumption, and rejected, by Hidalgo (2023, p. 3) and by Amoako (in Lin, 2012, p. 194).

**Table S2. No school of catching up objects to keeping the import open and learning from its use, and the schools divide over how far ahead of comparative advantage to aim.** Position of each school on five options for a country that imports a technology it does not make: Yes, No, If (on a condition), Split (authors of the school disagree) or Silent (no position in the texts read).

| Option | 1. Trade-regime critics | 2. Institutions first | 3. Follow comparative advantage | 4. Discovery and relatedness | 5. Developmental state | 6. Structuralism | What the evaluations show (summary) |
| --- | --- | --- | --- | --- | --- | --- | --- |
| A. Import and wait for capability to follow | Yes | Silent | No | No | No | No | Users gain; capability does not follow |
| B. Keep the import open and learn from its use | Yes, for general inputs only | Silent | Yes, in step with industry | Yes | Yes | Yes | The strongest evidence, at the level of firms |
| C. Step to the nearest activities | No to choosing sectors | Silent | Yes | Yes, but not alone | If, as a first stage | If, with upgrading | Entry is feasible; upgrading is not automatic |
| D. Aim far ahead, with discipline | No | Doubts that it lasts | No, until near the frontier | If, as a small | Yes | Yes | Output rises, the welfare gain is |

| Option | 1. Trade-regime critics | 2. Institutions first | 3. Follow comparative advantage | 4. Discovery and relatedness | 5. Developmental state | 6. Structuralism | What the evaluations show (summary) |
|---|---|---|---|---|---|---|---|
| | | | | share with a time limit | | | small, and failures are costly |
| E. Wall off the home market | No | Silent | No | No | Split | No, after its own critique | Negative for broad and lasting protection |

*Note*. Sources by row. A: Krueger (in Lin, 2012, pp. 49–50); Lin (2012, pp. 24–25, 204); Rodrik (2004, p. 9); Hidalgo et al. (2007, pp. 486–487); Stiglitz (in Lin, 2012, p. 60); Prebisch (1950, p. 2). B: Krueger (in Lin, 2012, p. 49); Baldwin (1969, p. 298); Lin (2012, pp. 25, 73); Hidalgo (2023, p. 3); Rodrik (2004, pp. 21–25); Amoako and Lim (in Lin, 2012, pp. 194, 201–203); CEPAL (1990/1998, p. 861). C: Krueger and Pack (in Lin, 2012, pp. 52, 196); Lin (2012, pp. 161–162); Hidalgo (2023, pp. 7–9, 13); Amoako and Lim (in Lin, 2012, pp. 194–195, 202); Chang (in Lin, 2012, p. 138); UNCTAD (2026, ch. III). D: Pack (in Lin, 2012, pp. 197, 199–200); Pack and Saggi (2006); Acemoglu and Robinson (2012, chs. 5, 15); Lin (2012, pp. 73, 353, 355); Hidalgo (2023, pp. 7–9); Rodrik (2004, pp. 22, 37); Chang, Amoako and Lim (in Lin, 2012, pp. 124, 195, 204); Prebisch (1950, p. 2); Fajnzylber (1990/1998, p. 829). E: Baldwin (1969, p. 298); Krueger (1978, pp. 284, 290); Lin (2012, p. 18); Hidalgo (2023, p. 3); Chang (in Lin, 2012, p. 124); Greenwald and Stiglitz (2006, p. 145); Fajnzylber (1990/1998, p. 829). Lin (2012) prints the comments of Krueger, Rodrik, Stiglitz, Pack, Amsden, Amoako and Lim and the debate with Chang. Acemoglu and Robinson (2012) is cited by chapter, because the copy read is an e-book without print pages.

The six schools are a grouping, and authors straddle them: Rodrik writes in schools 2 and 4, and Stiglitz is placed in school 5. The last column summarizes the evaluations collected for this review, which concern manufacturing and agriculture; none evaluates a policy on AI.

## S2.3. The routine cognitive exports that cheap machine cognition competes with are many times larger than what developing countries pay for AI, and no series measures their price (Sections 2.3 and 3.3)

Section 2.3 states that cheap machine cognition may lower the price of the routine cognitive work that developing countries sell (Korinek & Stiglitz, 2021), and that no series measures it yet; Section 3.3 adds that a rented model competes with the exports that could pay for it.

The exports at stake are large. India’s technology industry estimated its exports in the fiscal year 2025-26 at US$246 billion and its revenue at US$315 billion (Nasscom, 2026), and the Reserve Bank of India recorded software exports of US$147.0 billion in IT services and US$56.0 billion in business process services for that year (Reserve Bank of India, 2026). The Philippine IT and business process industry earned more than US$40 billion in 2025 and employed 1.9 million people (Desiderio, 2026). What developing countries pay for AI in money is small against these sums. They paid the two largest model developers

less than about US$9 billion in 2025, and probably far less: the bound adds Anthropic’s revenue from outside the United States, about US$1.2 billion (Kepler, 2026), to an assumed 27% to 60% of OpenAI’s revenue of US$13.1 billion, a figure from leaked accounts (Zitron, 2026), and developing countries are an unknown part of both (my calculation). The bound is about 0.02% of the GDP of low- and middle-income countries, US$41,479 billion in 2025 (World Bank series NY.GDP.MKTP.CD; my calculation). India’s technology exports alone are about 27 times the bound, and the Philippine industry’s revenue more than four times.

Exposure is not loss. Nasscom still estimated growth for 2025-26, with net hiring of 135,000 (Shinde, 2026), and the support agents of the one causal study became more productive with an AI assistant (Brynjolfsson et al., 2025). The test that Singer asked for was the “factoral terms of trade” (Singer, 1984, p. 284), what an hour of the periphery’s work buys of the center’s product. At a fixed capability, whose price falls about tenfold a year (Appenzeller, 2024), those terms improve. The channel that could reverse them is a fall in the price of the routine cognitive work that developing countries export, and no series of that price was found for this review.

## S3.1. The four inputs are documented in every channel, their share from developing countries is measured in none, and only business accounts are kept out of training by default (Section 3.1)

Section 3.1 states that four inputs enter the models at the data layer (content, usage data, paid data work and know-how), that the true share of developing countries in them is not publicly measured, and that by default the providers may train on individual accounts while only costly business accounts are excluded. Table S3 documents the first two claims, Table S4 the third, and the note that follows the three qualifications that Section 3.1 attaches to the flow.

**Table S3. Each of the four inputs is documented, and the share that comes from developing countries is measured for none.** The channels that carry the four inputs to the models, what is documented, what is measured and who sets the terms, as of November 2026.

| Input and channel | What is documented | What is measured | Who sets the terms |
| --- | --- | --- | --- |
| Content: web text for pre-training | Twelve languages written almost only in developing countries hold 4.51% of the pages in Common Crawl’s crawl of October 2026, and 16.76% with Spanish, | The language of pages only; what developers’ | Crawlers and model developers |

| Input and channel | What is documented | What is measured | Who sets the terms |
|---|---|---|---|
| | Portuguese, Arabic and Chinese; English holds 42.56%, its authors unlocated | filters and weights keep is not disclosed | |
| Content: posts, video and speech on platforms | Meta, X, TikTok and Google state that they train on users’ public content; YouTube supplies 69% of speech hours and 71% of video hours in public datasets | Users by region only | Platforms, with regulators in a few countries |
| Content: commissioned and open collections | Vaani (India), 31,255 hours of speech under an open license; 7,200 hours of African speech in Meta’s speech model; LatamGPT’s corpus | Hours and tokens of each collection | The collectors’ licenses |
| Usage data: what users type, accept and reject | Individual accounts used for training unless the user opts out; business and API accounts excluded by default (Table S4) | Users and traffic by country; Brazil, more than 50 million monthly users of ChatGPT (OpenAI, 2026i) | Providers; regulators in a few countries |
| Paid data work | A median of US$0.80 to US$2.00 an hour in surveys in Kenya and India | Surveys of single years; no vendor reports workers or payments by country | Vendors and platforms |
| Know-how: work done with the tool | An assistant learned from the recorded conversations of 5,172 support agents, 89% of them outside the United States; terms that assign workers’ “know how” to the platform; building blocks of deployments reused across customers | Nothing | Contracts and statements of work that are not published |

*Note*. Sources: Common Crawl (2026); Meta (2023), X Help Center (n.d.), TikTok (2026) and Growcoot (2025) for the platforms; Pulikodan et al. (2026), Omnilingual ASR team et al. (2025) and Florez et al. (2026) for the collections; Longpre et al. (2024); Rani et al. (2024); Brynjolfsson et al. (2025, p. 902). The knowledge built from the inputs is held where the models are: organizations headquartered in North America and Europe released the public post-training datasets that hold 93% of text tokens, and those in Africa or South America “fewer than 0.2%” in any modality (Longpre et al., 2024). That audit counts who compiled the data, not whose content it is. The 4.51% is a floor for raw web text, not a share of any training mix, because English, Spanish, Portuguese, Arabic and Chinese are written in both groups of countries and no source locates their authors.

**Table S4. At every provider whose terms could be read, individual accounts are eligible for training whether their users pay or not, business and API accounts are excluded by default, and the exceptions follow regulators, not income.** Terms for users’ content by provider and type of account, as read in November 2026.

| Provider and product | Individual accounts, paid or not: training | Business, enterprise and API accounts | Advertising | Differences by jurisdiction |
|---|---|---|---|---|
| OpenAI (ChatGPT, Sora, Operator) | “we may use your content to train our models”; the user can opt out | Not trained on by default | In the free and Go tiers from 9 February 2026 in the United States, matched to the conversation’s topic and past chats; 89 countries by 21 October 2026 | None documented |

| Provider and product | Individual accounts, paid or not: training | Business, enterprise and API accounts | Advertising | Differences by jurisdiction |
| --- | --- | --- | --- | --- |
| Anthropic (Claude Free, Pro, Max, Claude Code) | Trained on unless the user opts out, from 8 October 2025, with the setting switched on for existing users; five years of retention where training is allowed; feedback and material flagged for safety review stay usable after an opt-out | Commercial terms, the API and cloud platforms excluded | None documented | None documented |
| Google (Gemini apps) | A setting controls training; keeping chats out of training also turned off personalization based on past chats, until the controls were updated in November 2026; reviewed chats kept “for up to three years” | Work and school accounts “may be subject to different data handling terms” | By default, Gemini chats “are not being used to show you ads” | Google Ireland is the provider for the European Economic Area and Switzerland |
| Microsoft (Copilot, consumer) | Trained on, except listed categories and opt-outs | Commercial data not used for foundation models | Personalized ads have a separate setting | The older version of the app does not train on data from Brazil, China (excluding Hong Kong), Israel, Nigeria, South Korea and Vietnam, “until further notice” and with no reason given |
| GitHub Copilot (Free, Pro, Pro+) | Interaction data from 24 April 2026, including outputs that the user accepted or modified | Business and Enterprise not affected | Not applicable | None documented |
| Meta (Meta AI) | Public posts and interactions with the assistant used | Not applicable | Chats with the assistant personalize ads from 16 December 2025, with no opt-out | The United Kingdom, the European Union and South Korea excluded |
| DeepSeek | Personal data used for training, with “the right to opt-out”; stored in China | The developer terms read contain no commitment not to train | “WE DO NOT ENGAGE IN TARGETED ADVERTISING” | A section for the European Economic Area, Switzerland and the United Kingdom |
| ByteDance (Doubao) | May be used for training after de-identification; a setting turns it off | Governed by the organization’s agreement | Not stated in the part read | Policy updated 2 December 2026, in effect from 9 December 2026 |
| Alibaba (Model Studio) | Consumer terms (NA) | No training on business data without separate consent | (NA) | (NA) |
| Moonshot (Kimi API) | Consumer terms (NA) | API data “will not be used to train or improve Kimi models” | (NA) | (NA) |

*Note.* Sources: OpenAI (2026a, 2026b, 2026d); Anthropic (2025a, 2025b); Loizos (2025); Google Support (2025, 2026a, 2026b); Google (2026); Microsoft (2026); GitHub (2026); Reuters (2025); Meta (2023); Zeff (2025); DeepSeek (2026);

ByteDance (2026a, 2026b); Alibaba Cloud (2026); Moonshot AI (n.d.); King et al. (2025, Table 1) for the providers whose policies specify no opt-out. A protection that a provider grants and may withdraw, such as Microsoft’s exclusion of six jurisdictions, is a concession, not a right. Who sits on the default tier is unmeasured: that most users in developing countries hold individual accounts is plausible, not shown. Where data protection laws exist in developing countries, they are “rarely enforced” (World Bank, 2026a, p. 212). Rich markets without a ruling, the United States among them, get the same default as poor ones.

### Three qualifications on the flow: its volume is unmeasured, no single supplier is indispensable, and nothing can be withheld once it is in the weights

Section 3.1 asks whether the periphery could withhold this raw material and answers that original data may become scarcer, with three qualifications. The tradition of 1950 held that the raw input goes out and the processed product comes back. For AI, the circuit runs, but differently in three respects. First, its volume is unmeasured: the shares of Table S3 are floors or counts of curators, and no source measures what the training mixes take from developing countries. Second, no single supplier is indispensable: users and workers in rich countries supply the same inputs on similar terms, so a country that withheld its content and usage would remove only its own part of the flow. Third, nothing can be withheld once it is in the weights, because what a model has learned from past use stays in the model. Synthetic data lowers the fresh content needed, as in Microsoft’s Phi-4, whose pre-training mix is 40% synthetic (Abdin et al., 2024), but it comes from models trained on real data, so the dependence “no desaparece, sino que se desplaza” (Jordán, 2026, p. 7). Singer had counted against primary exporters the same kind of progress, “a reduction in the amount of raw materials used per unit of output” (Singer, 1950, p. 479).

## S3.3. Only the advertising part of what users pay in use can be projected, and the providers sell straight to consumers and ship their own tools to firms (Section 3.3)

Section 3.3 states that what users pay in use is unmeasured and that only its advertising part can be projected, and that the providers hold the customer relationship: they sell straight to consumers and ship their own tools to firms.

### The advertising leg: about US$0.14 billion to US$0.85 billion in 2026 and US$1.7 billion to US$6.4 billion in 2030, for users in developing countries who pay no money

About 94% of ChatGPT’s weekly users paid no subscription in March 2026 (my calculation from OpenAI, 2026c). Of what they pay in kind, only the advertising leg can be put in money, as a dated projection. At the low end, OpenAI’s advertising run rate of US$1 billion on 31 August 2026 (OpenAI, 2026j) is multiplied by the share of middle-income countries in the traffic, 40% to 50% (Liu & Wang, 2024; World Bank, 2025), and by a relative yield of 0.34 to 0.42, which is that of Facebook’s users in Asia-Pacific and the rest of the world in 2023 (Meta Platforms, 2024; my calculation). At the high end, a forecast of revenue of US$2 (2026) and US$15 (2030) per user who pays no money (forecasts cited by Hilbert, 2025, p. 3) is multiplied by about 850 million such users, held at that number, and by the same share of 40% to 50%. The result is about US$0.14 billion to US$0.85 billion in 2026 and about US$1.7 billion to US$6.4 billion in 2030, where the low end applies the lower share and the lower yield to the forecast (my calculation). Because the relative yield comes from regions that include rich economies, the values are upper estimates. The other legs have no estimate: no price for consumer chats used in training and no study by country exist, and the stored history and the cost of leaving a provider are not priced. Revenue per user falls steeply with income: India had 16% of the 3.8 billion downloads of generative AI apps in 2025 and “less than 1 per cent” of their revenue from purchases in the apps (Das Gupta, 2026), and in India ChatGPT has carried ads since August 2026, on its “Free and Go subscription tiers” (TechCrunch, 2026b).

## Sales straight to consumers: in India the providers offered paid plans at no money price, carried ads and shipped tools for firms between 2025 and 2026

India shows the position from which the providers sell. In 2025 three providers offered their paid plans at no money price: Gemini AI Pro for 18 months to 500 million customers of Jio, Perplexity Pro for a year to users of Airtel, and ChatGPT Go for a year from 4 November 2025 (Singh, 2025; TechCrunch, 2026a; Vengattil, 2025). In August 2026 OpenAI announced ads on ChatGPT’s “Free and Go subscription tiers in India”, starting with 50 brands (TechCrunch, 2026b). For firms, Anthropic shipped Claude Cowork and 11 plug-ins between January and 4 February 2026, and India’s index of IT stocks fell 5.87% on 4 February, a market’s reaction and not a realized loss (Moneylife, 2026; Reuters, 2026a). When access to the newest models was suspended from 12 to 30 June 2026, the impact on the largest IT firms was reported as “may be limited”, and HCLTech invested US$150 million in the Indian developer Sarvam AI (Sangani, 2026). India’s response has been to hedge toward domestic and open models, Chinese ones among them, while keeping the applications.

## S3.4. The default fits the colonial division of labor but not territory, force or trade monopoly, rich importers share much of it, and outside China no firm from a developing country leads in chips, cloud or models (Sections 3.4 and 4.1)

Section 3.4 holds the default against the features of the colonial relation (as conceptualized as ‘AI colonialism’ (Hao, 2022) and ‘Data colonialism’ (Couldry& Mejias, 2019)) in the sense that it fits its division of labor (inputs taken at no price, processing in the center, terms set outside) but not territory, force or trade monopoly, and that a drain of surplus is unmeasured; it adds that rich importers share the role and that, excluding China, no firm from a developing country is a leading supplier of chips, cloud or models. Section 4.1 draws on the same two tables for the chip layer and for Japan and the European Union. Table S5 gives the test, and Table S6 the stack.

**Table S5. Held against ten features of the colonial relation, the AI stack of 2026 fits five, fails four, and leaves the drain of surplus unmeasured; four of the five that fit hold also for Japan and the European Union at the model layer.** Each feature, the evidence of 2026 and the verdict, as of November 2026.

| No. | Feature of the colonial relation | The AI stack in 2026 | Also for Japan and the European Union? | Verdict |
| --- | --- | --- | --- | --- |
| 1 | Raw inputs are taken cheaply or unpaid | Content and usage data unpriced, taken through every channel and by default under consumer terms; paid data work at US$0.80 to US$2.00 an hour; know-how captured in deployment; minerals (Table S3) | (NA) | Fits, documented in every channel; the volume is not measured |
| 2 | Processing is done in the centers and the product is sold back | No leading chip, cloud or model firm in a developing country other than China (Table S6) | Yes, at the model layer | Fits |
| 3 | Terms are set outside, by firms and their home states | Three switches of the home state (V1 to V3) and the firms’ own terms on data, service and distribution (P, D) | Yes, at the model layer | Fits; firms and states align on some terms and conflict on others |
| 4 | Production on the periphery’s soil stays part of the investor’s economy | Hosting for foreign tenants; operators headquartered in the United States exempt from the license rule of November 2026 | Yes, at the model layer | Fits, in hosting countries |
| 5 | The product carries the centers’ language and knowledge | Curators in North America and Europe released 93% of the text tokens in the largest audit of public post-training datasets; the best models of 2024 score about 27 points lower in 16 African languages than in English | Yes, at the model layer | Fits; the audit measures who curated, not whose content |

| No. | Feature of the colonial relation | The AI stack in 2026 | Also for Japan and the European Union? | Verdict |
|---|---|---|---|---|
| 6 | Territorial rule and coercion | None; states are sovereign, sign agreements, tax and regulate | Not applicable | Fails |
| 7 | Participation is compulsory | Entry is voluntary and sought, and users gain; about 94% of weekly users of ChatGPT pay no money but pay in data, and leaving grows costlier with use | Not applicable | Fails; no one is compelled, and lock-in after entry is plausible and unmeasured |
| 8 | One metropole monopolizes supply | Developers in the United States and China, and open weights, at the model layer; chip supply spread over the United States, Taiwan, South Korea and the Netherlands, with the jurisdiction over chip export concentrated in one (S4.1) | Japan, South Korea, Taiwan and the Netherlands hold links of the chip chain | Fails at the model layer; at chips it fits for the jurisdiction over export, not for supply |
| 9 | The line between colonizer and colonized follows territory | The European Union, Japan, South Korea and the United Kingdom also plan around imported frontier chips, and small firms in the United States build on models they do not own | Yes | Fails |
| 10 | A drain of surplus to the metropole | In money, small so far (below about US$9 billion to the two largest developers in 2025; S2.3); in kind, unpriced, and only the advertising leg can be projected (S3.3) | Not measured | Unmeasured |

*Note.* Sources for the stack column: Tables S3 and S6; Longpre et al. (2024); Adelani et al. (2025). I compiled the ten features from Dos Santos’s description of colonial dependence (Dos Santos, 1970, p. 232), from the texts of 1950 (Prebisch, 1950; Singer, 1950) and from the literature on data and AI colonialism (Birhane, 2020; Couldry & Mejias, 2019; Hao, 2022; Kwet, 2019; Mohamed et al., 2020); no published source lists them together. Features 6 and 7, the two arguments from force, fail, and the literature that uses the word concedes both. Feature 9 is the strongest objection of substance. Features 2 to 5 hold for Japan and the European Union at the model layer, which is why Section 3.4 finds that rich importers share the role.

**Table S6. Rents sit upstream in chips and memory, most measured layers are highly concentrated, and developing countries outside China hold no leading position in any layer.** The six layers of Figure 2 and the State, by leading firms, concentration, operating margin and the place of developing countries and of China, as of November 2026.

| Layer | Leading firms (home economy) | Concentration | Operating margin | Developing countries, excluding China | China |
|---|---|---|---|---|---|
| L0 Minerals and energy | Mining and processing firms; China leads processing | Not measured as a market | Not available | The Democratic Republic of the Congo mined 68% of the world’s cobalt (2022) | 65% of natural graphite mining; over half of the processing of aluminum, cobalt and lithium |
| L1 Chips and memory | Nvidia (United States), TSMC (Taiwan), SK hynix and Samsung (South Korea), | Lithography with extreme ultraviolet light: one supplier (index 10,000). Foundry: TSMC 72.5% of revenue, second quarter of | Latest quarter: SK hynix 80%, Nvidia 66.9%, TSMC 58.7%; 49% | About 20% of the capacity for assembly, test and packaging, in Southeast Asia, a segment worth about 6% of value added; no ownership of a leading firm; licenses required for | 8.5% of foundry revenue; CXMT 9% of DRAM (third quarter of 2026); Huawei at most about 5% of Nvidia’s |

| Layer | Leading firms (home economy) | Concentration | Operating margin | Developing countries, excluding China | China |
| --- | --- | --- | --- | --- | --- |
| | ASML (Netherlands) | 2026 (index at least 5,350). High-bandwidth memory: three makers (about 3,600, third quarter of 2026). Accelerators: Nvidia over 60% of installed AI compute, 2025 (at least 3,600) | to 60% in 2025 | advanced chips to Brazil, Indonesia, Malaysia and Thailand since 19 November 2026 | computing power (2025 estimate) |
| L2 Compute | Amazon, Microsoft, Google (United States); Alibaba, Huawei (China) | The top three hold 61% of cloud infrastructure services, third quarter of 2026; infrastructure as a service, index at least 2,140 (2024) | Google Cloud 36.2% (third quarter of 2026); Amazon Web Services 35.4% (2025); CoreWeave 5.7% with a net loss (third quarter of 2026) | 23% of co-location capacity (lower-middle income 5%, low income under 0.1%); Africa 0.6% of world capacity; none of the 100 largest training clusters; three US firms held 87% of infrastructure as a service in India (2023) and 71% in Brazil (2021) | Alibaba 7.2% and Huawei 4.1% of world infrastructure as a service; about 15% of the performance of AI supercomputers |
| L3 Data | No single market: web platforms, licensed archives, annotation firms such as Scale AI (United States) | Not measurable | Not available | Low- and middle-income countries carry 40% of the traffic to online gig platforms (2023, all gig work) and supply annotation labor and usage data (Table S3) | Not covered |
| L4 Models | OpenAI, Anthropic, Google (United States); Alibaba, DeepSeek, Moonshot (China) | Three firms hold 95% of US enterprise spending through APIs, 2026, an investor’s survey (index at least 4,067) | Anthropic minus 176% (2025) and minus 3.8% (January to September 2026); OpenAI minus 160% of revenue (2025, leaked accounts) | No notable model in 2025; most local work adapts imported base models (Table S9) | 35 notable models in 2025; 41% of downloads from Hugging Face (year to March 2026) |
| L5 Applications | OpenAI, Google, Microsoft, many start-ups | ChatGPT 55.5% and Gemini 25.6% of visits to generative AI websites (August | Gross margin of AI products 45% (2025, | Mainly users: middle-income countries generated over 40% of ChatGPT’s traffic (mid-2025); developing countries, China | US$12.41 billion of investment in AI (2025) |

| Layer | Leading firms (home economy) | Concentration | Operating margin | Developing countries, excluding China | China |
| --- | --- | --- | --- | --- | --- |
| | | 2026); business applications fragmented | an investor’s survey) | included, hold 14% of AI start-ups and 9% of AI venture funding | |
| The State, across layers | The US government; China’s government for its own stack | Not a market | Not applicable | Terms set in the United States and China (S4.1) | Sets its own export rules and runs a parallel stack |

*Note*. Sources: Narechania and Sitaraman (2024, p. 113); Menlo Ventures (2026), an investor in Anthropic, for the model layer; Stanford HAI (2026) for notable models and investment; Hugging Face (2026); company results for the margins; U.S. Bureau of Industry and Security (2026b) for the licenses. By row: L0, UNCTAD (2024, p. 5); L1, TrendForce (2026), Counterpoint Research (2026), Stanford HAI (2026, ch. 1, p. 30), Varadarajan et al. (2024, pp. 10, 20), Evertiq (2026; my sum of the Chinese foundries in its ranking) and McGuire (2025); L2, Synergy Research Group (2026), Gartner (2025), World Bank (2025, 2026b, p. 5), United Nations High-level Advisory Body on Artificial Intelligence (2024, p. 14), Gambacorta and Shreeti (2025, p. 6) and Pilz et al. (2025); L3, World Bank (2023); L4, Zitron (2026) for OpenAI and Stanford HAI (2026, ch. 1, p. 16); L5, Kobayashi (2026, reporting Similarweb), ICONIQ (2026, an investor in Anthropic) and World Bank (2025), with my calculation of the complements. The index is the Herfindahl-Hirschman index of concentration (0 to 10,000), as a lower bound calculated from the shares that each source publishes (my calculation). Every measured layer or segment exceeds the index of 1,800 that the 2023 US Merger Guidelines use as a presumption threshold, except cloud infrastructure services, whose index of at least 1,290 uses only the top three shares; the measures (supplier counts, revenue, spending, installed capacity, visits) are not strictly comparable. The 95% of the model layer is US enterprise spending through APIs in a survey by Menlo Ventures, which puts Anthropic first with 55%; other measures put other firms first. No source measures how much of the capacity located in developing countries they own.

## S4.1. One state issues the licenses for advanced chips, and the one relaxed control on record came through rare earths (Section 4.1)

Section 4.1 states that a place in the chip layer brings the income of that layer but not the license, because the jurisdiction over chip export is concentrated in one state, the U.S., and that the one relaxed control on record was obtained by China with rare earths in 2025. For the stack it draws on Table S6, for Japan and the European Union on Table S5, and for the types of country on Table S11.

### The jurisdiction over chip export: the rules of 2026 decide where advanced chips may go by where the buyer is headquartered

Chips for AI are designed and made across several economies: the leading accelerators are designed in the United States, fabricated by TSMC in Taiwan, fitted with memory from South Korea and made on lithography machines from the Netherlands (Table S6). The licenses that decide where advanced chips may go are issued by one state. The US export license rules change constantly, as, for example, the rule of 16 November 2026, published on 19 November, requires a license for advanced chips bound for Brazil, Indonesia, Malaysia, Singapore and Thailand, except for consignees headquartered in the United States that report monthly. It also requires a license where a data center anywhere gives more than 12,000,000 units of aggregate computing performance to firms headquartered in China, in other countries of the same US country group or in Macau, and gives existing data centers 90 days (U.S. Bureau of Industry and Security, 2026b). This will surely have changed by the time the reader reads this. The takeaway is that where the buyer is headquartered, not where the chip is installed, thus decides access in the four upper-middle-income economies that the rule names. Host states align: Malaysia has required its own permit to export, transship or move in transit US AI chips since 14 July 2025, under its Strategic Trade Act of 2010 (MITI, 2025). The US plan for AI of July 2025 directs the use of the foreign direct product rule “to lengthen the government’s reach beyond only its domestic production” (Davis Polk, 2025, summarizing the plan).

## Rare earths: China delayed its controls of October 2025 and the United States suspended a rule of its own, and both suspensions now end on 10 January 2027

As an example of bargaining in the upstream layers of the stack, in October 2025 China announced controls “intended to limit the export of all products with components that contain more than 0.1 percent rare earths from China”. After the two presidents met in Busan, China’s commerce ministry announced on 9 November 2025 “a one-year delay in the implementation of certain rare earth export controls”, while its licensing of seven rare earths of April 2025 stayed in place. Chinese firms “control roughly 89 percent of global rare-earth refining” (Burnham & Lazarow, 2025). On 12 November 2025, after a trade agreement between the United States and China, the US Bureau of Industry and Security suspended for one year, effective 10 November 2025, its Affiliates Rule of 30 September 2025, which “would automatically apply export license requirements (effectively, export restrictions) to foreign entities owned 50% or more by certain restricted parties”; on 9 November 2026 it extended the suspension “through January 10, 2027” (Dechert LLP, 2026). China’s Announcement No. 58 of 2026 keeps its rare-earth measures of 2025 suspended from 11 November 2026 to 10 January 2027 (MOFCOM & GAC, 2026). Both suspensions end on the same day.

# S4.2. Open models trail by more in African languages, LatamGPT’s cost has two counts, a rented server beats a commercial host only near full use, and held copies kept running in the 2026 suspension (Section 4.2)

Section 4.2 states that since January 2026 the best open models have trailed the best closed ones by about four months on one index of capability, and by more in African languages; that LatamGPT was launched on US$550,000, or about US$3 million by another count; that a rented server beats a commercial host of the same model only when it runs at a large scale and its full capacity is continuously in use; and that copies already held kept running when two closed models were suspended in 2026.

## The gap in African languages: about 20 points out of 60 on a knowledge test, when the general leaderboard showed under 1%

On the general Arena leaderboard of text, the best open model trailed the best closed one by 7 points, 0.5% of the score, in August 2024, and by 49 points (3.3%) in March 2026; the AI Index concludes that the gap “reopened in 2025 after briefly closing in 2024” (Stanford HAI, 2026, ch. 2). On a knowledge test in African languages (AfriMMLU), the best closed model of 2024, GPT-4o, scored 60.0, and two mid-sized open models of that generation scored 39.9 (Gemma 2 27B) and 39.4 (Llama 3.1 70B), about 20 points less; on a test of inference in the same languages (AfriXNLI) the three scored 64.3, 42.8 and 38.0 (Adelani et al., 2025). The two measures are not on one scale, and no measure of the gap in months exists for African languages. The lag is also longer on private benchmarks (“roughly 8-10 months” against “roughly 4-6 months” on public ones; Ihle, 2026) and for models small enough for one consumer graphics card, the hardware that a low-income setting can buy.

## LatamGPT’s cost: US$550,000 in cash and about US$3 million mobilized, by two counts that are not reconciled

LatamGPT adapted Meta’s Llama 3.1 70B with “data from 20 countries” and “more than 75 institutions” and was launched on 10 February 2026 (AFP, 2026; Herrera, 2026; LatamGPT, 2026). The press reported “funding of $550,000” in cash (de Santos, 2026), and the regional index that its institution co-publishes counts about US$3 million mobilized (CEPAL & CenIA, 2025, p. 60). Neither source says how the two figures relate. The first version was trained on a US cloud (de Santos, 2026).

**Table S7. A rented server beats a commercial host of the same open model only when it runs near its full capacity, and self-hosting beats frontier prices only at high volume.** Prices of the three arrangements for using an open model (hosted by the token, rented accelerators, owned hardware) and the break-even of running one’s own copy, in US dollars.

| Item | Value | Source |
| --- | --- | --- |
| Hosted open model, per million tokens | 23 cents for open models against US$1.86 for closed models, May to September 2025, on one routing platform; US$0.13 against a blended US$0.70 in US enterprise use, 2026 | Nagle and Yue, as reported by Eastwood (2026); Menlo Ventures (2026), an investor in Anthropic and OpenRouter, survey estimates |
| Rented accelerator (Nvidia H100), per GPU-hour | Median US$3.95 on demand across 46 providers, week of 16 November 2026, up 32% in twelve months; US$2.75 on an index of specialist clouds, 27 July 2026 | GetDeploying (2026); Li (2026) |
| Owned hardware | One H100 card about US$31,000 (August 2026); “a complete 8-GPU HGX H100 server is estimated at $250,000 to $320,000” | A compilation of vendor and reseller figures (IntuitionLabs, 2026) |
| One server of eight accelerators, rented all year | About US$193,000 to US$277,000 | 8 accelerators times US$2.75 or US$3.95 times 8,760 hours (my calculation) |
| Break-even of self-hosting against the prices of frontier services | “viable primarily for organizations with extreme high-volume processing requirements (≥50M tokens/month) or strict data residency mandates”; payback in “2 years for medium models and 5 years for larger models”; hardware and electricity counted, staff not | Pan et al. (2025) |
| Break-even of a rented server against the same open model on a host | About 12 billion to 100 billion tokens a month, 67% to 96% of the server’s capacity, at the hosted price of 2025 and the serving efficiency that DeepSeek reports for its own system | My calculation, with DeepSeek’s figures as reported by Chen (2025) |
| A routing platform’s own comparison | A self-run setup of H200 accelerators “never breaks even” against the cheapest hosted endpoint that keeps no data; two B200 accelerators need about 76% load | OpenRouter (2026), prices of October 2026; it sells hosted access |

*Note*. The threshold of about 50 million tokens a month compares self-hosting with the prices of frontier services, whereas a country that holds an open model compares it with the same model on a host, where the break-even is far higher. Running one’s own copy is thus bought for control, and filling a server needs pooled public demand.

## Held copies in the 2026 suspension: the provider’s two frontier models were withdrawn for 18 days, and copies held outside its service kept running

In June 2026 a US directive on access to two frontier models by foreign nationals led their provider, which had “no reliable way to verify nationality in real-time”, to suspend both models for all users from 12 to 30 June (Anthropic, 2026b, 2026c). The provider’s other models stayed available (Anthropic, 2026b). Copies of open models that users already held run outside the provider’s service and kept running, as did the models of other providers (my reading of the two statements). The episode tests holding against a stoppage by one provider; it does not test a stoppage by several providers at once, or a switch on chips (V1).

## S4.3. The licensing rules of the 1970s were relaxed by 1991, no payment of Nigeria’s US$220 million fine is reported, and agreements between governments and providers are silent on the terms of use (Section 4.3)

Section 4.3 states that the approvals of technology contracts of the 1970s built no capability by themselves and had been relaxed by 1991 to compete for investment, that after Nigeria fined Meta US$220 million no payment is reported, and that agreements between governments and providers are still silent on the terms of use.

### The licensing rules of the 1970s changed terms and prices, built no learning by themselves, and were relaxed by 1991

Decision 24 of the Andean Group, adopted on 31 December 1970 and in force from 30 June 1971, required approval of every contract importing technology, refused clauses that barred exports or handed the licensee’s improvements to the licensor, and barred royalties from a subsidiary to its parent (Andean Group, 1970, Arts. 18, 20, 20(f), 21). Such rules changed terms and lowered prices. By 31 August 1975 Mexico’s registry had rejected 1,219 of 3,692 contracts (33%), for their price or for “unjustified burdens” in about four of five rejections, while payments leaked into fees for “technical services not rendered” (Camp & Rojas Magnon, 1976, pp. 7, 9, 24). They did not build capability: opportunities for learning by doing were “consistently missed” (Mytelka, 1978, p. 101). The rules were then relaxed. Chile left the Andean Pact in 1976 over its rules on foreign capital (Thornton, 1983; Urrutia, ca. 1980, p. 3), Argentina’s Law 22.426 of 1981 kept approval only for contracts within a foreign group (Argentina, 1981, Art. 2), and the code of conduct on the transfer of technology negotiated at UNCTAD broke down in 1985 over “practices between related enterprises” (Raghavan, 1985; UNCTAD secretariat, n.d., para. 17). By 1991 the Andean Group’s Decision 291 asked only that contracts be “registered with the competent national agency” (Andean Group, 1991, Art. 12). The precedent supplies the mechanism, a rule that conditions the import of technology on its terms, and three differences limit it: know-how now flows from the user to the provider, the terms are standard, and the user keeps only the outputs.

## Nigeria’s fines on Meta: the US$220 million fine was upheld and appealed with no payment reported, and the US$32.8 million fine ended in a consent judgment

Two Nigerian authorities fined Meta. The Federal Competition and Consumer Protection Commission fined Meta and WhatsApp US$220 million, and a tribunal upheld the fine in April 2025 (Ijagwu, 2025). Meta appealed and said that it “might withdraw from the Nigerian market” (World Bank, 2026a, p. 325), and no payment is reported. The data protection regulator fined Meta US$32.8 million, and that case ended in a consent judgment under which Meta “bore no financial liability except agreeing to offset the legal fees Nigeria incurred” (Ede, 2026).

**Table S8. The agreements read between governments and AI providers write no term on training or data use, and the countries with capital, markets or strategic weight get hosting in the country.** Four agreements on one grid, as read up to 23 November 2026.

| Term | Chile and OpenAI | Rwanda and Anthropic | United Kingdom and OpenAI | Germany and OpenAI |
| --- | --- | --- | --- | --- |
| Date and form | Memorandum signed on 16 November 2026, as reported; not binding except two sections | Memorandum of 17 February 2026, for three years; it codifies an agreement on education of 18 November 2025 | Memorandum of July 2025, “voluntary, not legally binding” | Company announcement with SAP, September 2025 |
| What was read | The text (three pages, without a signature block) | Anthropic’s two announcements and the education ministry’s release; no text of the memorandum was found | The text | The announcement |
| Binding clauses | Prior written approval of public communications (Section 3); confidentiality with no time limit (Section 5) | None stated | None | Not stated |
| Training, data use, outputs | No term | No term stated | (NA) | (NA) |
| Hosting or residency | “no commitment to infrastructure located in Chile”; OpenAI has no residency region in Latin America | Not stated | A residency region; AI Growth Zones to explore | SAP’s Delos Cloud in Germany, “To ensure sovereignty” |
| Money and price | “no investment or purchasing commitment” (OpenAI, as quoted by Constantin, 2026) | “Anthropic will cover LLM/API-related costs” of the learning companion and of access to Claude (ministry release) | None stated | Not stated |
| Products and their tier | Offerings “may include ChatGPT Work, Codex, ChatGPT Edu”, products for organizations, which | Up to 2,000 teachers and a group of civil servants trained; graduates get “a year of access to Claude tools, such as | (NA) | (NA) |

| Term | Chile and OpenAI | Rwanda and Anthropic | United Kingdom and OpenAI | Germany and OpenAI |
| --- | --- | --- | --- | --- |
| | OpenAI’s business terms cover (my reading); no seat count | Claude Pro for individuals”, a consumer plan, and government developer teams get Claude Code | | |
| The government’s word on data | Training “podrá realizarse con datos abiertos, nacionales e internacionales, y con datos sintéticos”; no personal information of citizens and no confidential State databases (ministry, as reported by Ossandón, 2026) | “with safeguards for privacy and academic integrity” (minister, ministry release) | None | None |
| Publication | The ministry released the text on 17 November 2026; a news site reported a denial of access the same day | Known from announcements that give scope and duration | Published in full | Announcement |

*Note*. Sources: Ministry of Science, Technology, Knowledge and Innovation of the Republic of Chile and OpenAI (2026); Martínez (2026); Ossandón (2026); Constantin (2026); Anthropic (2025c, 2026e); MINEDUC (n.d.); Department for Science, Innovation and Technology (2025); OpenAI and SAP (2025); OpenAI (2025) for the residency regions. Neither Chile’s memorandum nor Rwanda’s announcements write a term on data. By plan name, Chile’s offerings are products for organizations, while the seats for Rwanda’s educators are Claude Pro for individuals, a consumer plan on which Anthropic trains “unless you opt out” (Anthropic, 2025b); whether those seats run on other terms is not stated. Chile’s own purchasing guidance of March 2026 advises barring the use of confidential, reserved or secret State data, personal data included, “para reentrenar o mejorar modelos, propios o de terceros” (ChileCompra, 2026). Chile signed two weeks before its data protection law (Ley 21.719) was due to take effect, while Congress was voting to postpone it; Ley 21.855 moved its entry into force to 15 October 2027 a week later (Chile, 2026).

## S4.4. Critics and defenders of import substitution agree on selective, temporary support aimed at learning, none of 20 identified cases uses blanket protection, and more than half of the public-sector AI systems on record in Latin America serve law enforcement (Sections 4.4 and 4.5)

Section 4.4 states that protective support should be selective and temporary and aim at learning directly, that none of the 20 identified cases (non-exhaustive, but non-selective convenience sample) works with blanket protection of the home market, that about half of them adapt a foreign model and about a quarter train one of their own, and that of the public-sector AI systems on record in Latin America more than half serve law enforcement. Section 4.5 adds that nearly all the cases on record started in 2023 or later.

## Where the critics and the defenders of import substitution agree: protection that is blanket and permanent fails, and support should aim at learning

The structuralist insiders and the neoclassical critics of import substitution agree on five points. Blanket, permanent protection fails: Prebisch held that “a selective protection policy is a preferable instrument” (1959, p. 257, as quoted by Nassif, 2024), and Krueger (1978, p. 290) faulted “overall protection” (see also Krueger & Tuncer, 1982). Export markets discipline producers: Hirschman (1968, p. 30) proposed tying incentives to “export targets”. The instrument should fit the problem (Baquie et al., 2025), so that a subsidy or public provision usually ranks above a tariff: Prebisch held that “protection by itself does not increase productivity” (as quoted by Nassif, 2024), and the critics agree (Baldwin, 1969; Bhagwati et al., 1969; Pack & Saggi, 2006, p. 272). Learning is the purpose, and it does not come by itself: Hirschman (1968, p. 8) found the “training in innovation” missing, and Baldwin’s remedy was “a direct subsidy devoted to knowledge acquisition” (1969, p. 304). And the capacity of the state decides the outcome (Evans, 1995; Amsden, 1989; Noland & Pack, 2003, p. 100). The two sides dispute whether an ordinary state can run selective support without capture (yes under discipline for Cherif & Hasanov, 2019; rarely for Noland & Pack, 2003, p. 100), what the econometric record shows (Juhász, 2018; Lane, 2025; against Krueger & Tuncer, 1982), and whether openness builds capability by itself (Bruton, 1998).

**Table S9. None of identified twenty programs in low- and middle-income countries protects its home market, accelerators are imported in all of them, and about half adapt a foreign model.** Twenty cases by year begun, income group, funder, and how far each localizes compute, data and models, as of November 2026; India’s national mission is listed as the umbrella of three cases and not counted.

| Case; year begun | Income group | Funder; reported budget | Compute | Data | Model | Status, November 2026 |
|---|---|---|---|---|---|---|
| LatamGPT (led from Chile, regional); 2023 | Chile high; partners mostly middle | CenIA and CAF; US$0.55 million in cash, US$3 million mobilized | Rented abroad: AWS, partly in the United States | Local corpus on an imported base: 203.2 billion tokens in training, from a corpus of 296.5 billion (Florez et al., 2026) | Adapted: Llama 3.1 70B, under Meta’s license | Launched February 2026. An independent test found no detectable gain over the base (3.6 points, interval -1.6 to 8.8); 812 downloads a month (December 2026) |
| Brazil, national AI plan and Portuguese models; 2024 | Upper middle | The federal state, the national scientific computing laboratory, Petrobras, Serpro, Dataprev and private laboratories; a plan of R$23 billion | Domestic, state-owned, on imported technology | Local corpus (private models) | Adapted: Sabiá, GAIA (on Gemma 3); the state’s model not delivered | Bid session for a supercomputer canceled in October 2026, selection in 2027 |
| Mexico, Coatlicue; 2025 | Upper middle | The federal state; 6 billion pesos (US$340 million) | Not built | Not attempted | Not attempted | Due early 2028 |
| Argentina, Stargate; 2025 | Upper middle | Sur Energy, with a letter of intent from OpenAI; up to US$25 billion announced | Not built | Not attempted | Not attempted | No project filed by mid-2026 |
| India, IndiaAI Mission (umbrella, not counted); 2024 | Lower middle | The ministry of electronics and IT; outlay of ₹10,371.92 crore over five years (approved March 2024) | Domestic, private operators | Through the builders below | Through the builders below | ₹400.94 crore released by 9 February 2026 (3.9% of the outlay); ₹1,275 crore of compute subsidy committed by October 2026, 83% of it to nine model builders; about a fifth of the mission’s GPUs in use in March 2026, in a press report that names no source |

| Case; year begun | Income group | Funder; reported budget | Compute | Data | Model | Status, November 2026 |
|---|---|---|---|---|---|---|
| India, Sarvam; 2023 | Lower middle | Venture capital and HCLTech, compute paid by the state; US$234 million raised in 2026 | Domestic, private (Yotta) | Not evidenced | From scratch: 30 billion and 105 billion parameters (mixture of experts), a company and official claim; adapted in 2025 | Growing; valued at US$1.5 billion |
| India, BharatGen; 2024 | Lower middle | A public consortium led by IIT Bombay | Domestic, private (the mission’s compute) | From scratch, 25% Indic and the rest mostly English | From scratch: Param-1 (2.9 billion parameters); Param2 (17 billion) | 12 downloads at the release of Param-1 |
| India, Krutrim; 2023 | Lower middle | Ola’s founder; US$50 million at a valuation of US$1 billion | Domestic, private | Not evidenced | Adapted: Mistral NeMo architecture (inferred) | Assistant offline in April 2026; retreat to renting GPUs |
| South Africa, Lelapa (InkubaLM); 2023 | Upper middle | A start-up; about US$2.5 million | Rented abroad: Google Cloud, Singapore region | Mainly domestic: about 79% of tokens in African languages | From scratch: 0.4 billion parameters | 230 downloads a month (November 2026) |
| Masakhane (pan-African); by 2020 | Members mostly low and lower middle | Foreign philanthropy and cloud firms; grants of US$50,000 to US$250,000 | Rented abroad: cloud credits | Mainly domestic: open datasets | Not attempted | Active |
| Nigeria, N-ATLaS; 2024 | Lower middle | The ministry with Awarri; not disclosed | Rented abroad: AWS and Google Cloud | Local corpus on an imported base: 392 million tokens, partly machine-translated | Adapted: Llama 3 8B | 760 downloads a month (December 2026); “modest” gains in a community evaluation |
| Cassava (pan-African); 2025 | Site in South Africa | Private, Nvidia a shareholder; up to US$720 million reported | Domestic, African-owned private | Not attempted | Imported outright: resale of US models | Live in South Africa |
| Egypt, Karnak; 2026 | Lower middle | The state (Applied Innovation Center) | Not stated | Local corpus on an imported base: continued pretraining in Arabic | Adapted: Alibaba’s Qwen3-30B-A3B, Apache 2.0 | Launched February 2026; no benchmarks on the model card |
| Kenya, Microsoft data center; 2024 | Lower middle | Microsoft and the Kenyan state | Not built: stalled | Not attempted | Not attempted | “unlikely to go ahead” (May 2026); the government says it is not withdrawn |

| Case; year begun | Income group | Funder; reported budget | Compute | Data | Model | Status, November 2026 |
|---|---|---|---|---|---|---|
| Indonesia, Sahabat-AI and GoTo; 2024 | Upper middle | Indosat (Ooredoo, CK Hutchison) and GoTo | Domestic, foreign-controlled | Local corpus on an imported base | Adapted: the 9B model continues the pretraining of SEA-LION v3, itself on Gemma 2 under Gemma’s license; the 70B is on Llama 3.1; a newer 27B on Gemma 3 | Active; chips under a US license since November 2026 |
| Viet Nam (FPT, Viettel); 2024 | Upper middle since July 2026 | Domestic groups with Nvidia; FPT US$200 million | Domestic, private | Local corpus on an imported base | Adapted: Nemotron 3 Super | VT-Super-120B (May 2026) |
| Malaysia, ILMU; 2025 | Upper middle | YTL with Nvidia | Domestic, private | Local corpus on an imported base | Adapted: Nemotron; GLM-5.3 with Z.ai, a Beijing firm | Active; chips under a US license since November 2026 |
| Thailand, ThaiLLM; 2024 | Upper middle | The ministry, BDI and NSTDA; about 90 million baht | Domestic, state-owned (ThaiSC) | Local corpus on an imported base (inferred) | Adapted: Qwen3 lineage (inferred) | Launched April 2026, seven months late |
| Kazakhstan (KazLLM, AlemLLM); 2024 | Upper middle | A university institute, Astana Hub and the ministry, with the UAE’s Presight | Domestic, state-owned | Local corpus on an imported base | Adapted: Llama 3.1; AlemLLM with 01.AI’s support | The president notes weak interest; 600,000 requests |
| Turkey, Kumru; 2025 | Upper middle | VNGRS, a private firm | Not stated | Mainly domestic | From scratch: 7.4 billion parameters | Released October 2025 |
| Turkey, BİLGE; 2026 | Upper middle | TÜBİTAK BİLGEM | Not stated | Mainly domestic: Turkish | From scratch: 1 billion and 9 billion parameters; adapted: 27 billion | Not opened to the public |
| Tallies over the 20 cases | | Nine public or state-supported programs in operation; seven private firms or groups; three not yet operating; one research community | Domestic in 10 (state-owned 3, domestic private 6, foreign-controlled 1); rented abroad 4; not stated 3; not built 3. Accelerators imported in all 20; the one private project for an AI chip (Krutrim’s) scrapped | Mainly domestic 4; local corpus on an imported base 9; from scratch mostly on English 1; not evidenced 2; not attempted 4 | From scratch 5, of which only Sarvam’s and BharatGen’s Param2 exceed 10 billion parameters; adapted 10, four of them on a Chinese base or with Chinese support; imported outright 1; not attempted 4 | All nine public programs in operation, and 19 of the 20 cases, began in 2023 or later; Masakhane by 2020 |

*Note*. No case protects its market with a tariff, quota or ban. The cases are not one kind, and the counts are mine, from program pages, model cards, filings and press reports; download counts are monthly figures from Hugging Face. The year after each case is when the program was announced or begun or, for firms founded to build AI, the year of founding; for Brazil it is the national plan (Maritaca, maker of Sabiá, was founded in 2022), and for Kumru and BİLGE the first release or public presentation. Income groups are the World Bank’s. “Adapted” means continued training of a foreign base model on local data; “from scratch” means pretraining of new weights. Korea’s program and the proposal for Brazil are in Table S10 and are not counted here. Sources by case: LatamGPT, de Santos (2026), CEPAL and CenIA (2025, pp. 56–60), Florez et al. (2026), LatamGPT (2026) and Crafter Research (2026); Brazil, Grossmann (2024), Guandalini (2024), Magalhães (2025), Prickett Morgan (2025), Congresso em Foco (2026) and Rodrigues (2026); Mexico, Nares (2025) and Samon Ros (2026); Argentina, Buenos Aires Herald (2025) and Bordigoni (2026); IndiaAI, Press Information Bureau (2024), Das (2026), Mathew (2026) and Tulsian (2026); Sarvam, Sarvam AI (2026), YourStory (2026), India Science, Technology & Innovation (2026), Pandey (2025b) and Tulsian (2026); BharatGen, Department of Science and Technology (2024), Pandey (2025a, 2025b), Padmanabhan (2026) and Tulsian (2026); Krutrim, Mishra (2026), Outlook Start-Up Desk (2026) and Krutrim AI Labs (n.d.); Lelapa, Polhemus (2023), DeepLearning.AI (2023), Tonja et al. (2024) and Lelapa AI (n.d.); Masakhane, Orife et al. (2020) and Nderi (2026); N-ATLaS, NCAIR (n.d.), TechCabal (2025) and Ajayi and Oladipo (2025); Cassava, Akintaro (2025), Techpoint Africa (2025, reporting Bloomberg), Le Maistre (2026) and Ogungbangbe (2026); Egypt, ITIDA (2026) and Applied Innovation Center (n.d.); Kenya, Semafor (2026) and Reuters (2026b); Indonesia, Lim (2025), Espeso (2022), GoTo Company (n.d.), Sahabat-AI (n.d.), TNGlobal (2026) and U.S. Bureau of Industry and Security (2026b); Viet Nam, Metreau et al. (2026), Fortis (2024) and Viettel AI (2026); Malaysia, Wong (2025), Bernama (2026), Law (2026), Abdullahi (2026) and U.S. Bureau of Industry and Security (2026b); Thailand, Thian (n.d.) and Nation Thailand (2026); Kazakhstan, ISSAI (2026), Ishchanov (2026), Astana Hub (n.d.) and Malin (2025); Kumru, İçözü (2025); BİLGE, TÜBİTAK BİLGEM (2026) and Ekonomim (2026).

Among the programs reviewed for this supplement, Korea’s project for sovereign foundation models is the only contest with rounds of elimination, and a proposal published in Brazil in May 2026 names it as its inspiration (Nogueira, 2026). Table S10 sets the two side by side. Neither is counted among the 20 cases of Table S9, as Korea is a high-income economy and the Brazilian text is a proposal, written by the head of a firm that would compete under it. Both designs pay for the inputs of training a model from scratch, test the teams about every six months, drop teams after a test, and reserve part of the State’s purchases for models made at home. No tariff, quota or ban on foreign AI services appears in the ministry’s releases cited here or in the proposal.

**Table S10. Two designs that select by contest: Korea’s program and the proposal for Brazil.** Status of December 2026.

| | Korea: Sovereign AI Foundation Model project | Brazil: proposal for a national contest |
|---|---|---|
| Standing in December 2026 | A program of the Ministry of Science and ICT, in operation since August 2025. Three teams continue after two evaluations, and the ministry’s list of English releases shows no third evaluation up to 30 November 2026 (MSIT, 2026a, 2026d). | A proposal of 13 May 2026 by the founder and chief executive of Maritaca AI, a firm that trains language models for Brazil and would be among the teams funded. It is open to comments (Nogueira, 2026). |
| What must be made | A foundation model designed and pre-trained in the country from scratch. A model fine-tuned from a foreign one does not qualify: the weights must be reset and trained independently, though proven open-source resources may be used (MSIT, 2026a). | Language models trained from scratch. The first phase is meant for learning to train, and small models of a few billion parameters are expected from it (Nogueira, 2026). |
| What the State pays | GPUs provided to the teams. In 2025: 512 B200 or 1,024 H100 units for each team that was not itself a supplier, leased by the State from SK Telecom and Naver Cloud, both contestants, in a project of KRW 157.6 billion. In the first half of 2026: 768 B200 units per team, with about 1,000 planned | R$266 million of public money over 18 months, about US$53 million at the author’s rate of R$5 per US dollar: R$4 million for each of 20 teams, then R$12 million for each of 8 and R$30 million for |

| | **Korea: Sovereign AI Foundation Model project** | **Brazil: proposal for a national contest** |
| --- | --- | --- |
| | for the second half. Datasets in 2025: KRW 10 billion for joint procurement, KRW 2.8 billion per team and KRW 20 billion for broadcast video. Salaries and research funds for researchers recruited abroad, at a team’s request (MSIT, 2025, 2026b, 2026d). For the whole project the Brazilian proposal reports a budget of KRW 213.6 billion, about US$160 million (Nogueira, 2026). | each of 3. The first amount is the price of 32 B200 GPUs for six months, and each team may spend it as it sees fit. By the author’s account the total is about a quarter of the R$1 billion that Brazil’s plan for AI (PBIA) had proposed for a national language model (Nogueira, 2026). |
| The test | The goals are revised every six months, and evaluations followed in January and August 2026. Of 100 points, benchmarks give 40, a committee of outside experts 35 and users 25. In August the benchmarks were the Artificial Analysis Intelligence Index, an international index scored by its publisher (25 points), and a national test (15), and the users were 49 heads of AI start-ups (15) and 185 citizens (10) (MSIT, 2026a, 2026d, 2026e). | At the end of each six-month phase, a team’s score is the sum of its results on the benchmarks written by the teams, one each, and on 10 public benchmarks chosen by the committee. Training code and data are audited under confidentiality, and an outside auditor must be able to reproduce the reported results (Nogueira, 2026). |
| Teams dropped | Fifteen applicants, of which five teams were selected in August 2025. In the first evaluation NC AI did not pass, and Naver Cloud passed but did not meet the definition above; a fourth team, Motif Technologies, was then added by a new call. In the second evaluation Motif was dropped with 65.8 points against 69.0 to 70.6 for the others, although it led on the international index. SK Telecom, Upstage and LG AI Research continue (MSIT, 2025, 2026a, 2026b, 2026d, 2026e). | Twenty teams enter, chosen on their record by three language models used as judges. The best 8 advance to the second phase and the best 3 to the third. The author’s reason is that Brazil will not train relevant models in “a protected environment where no one is eliminated” (Nogueira, 2026). |
| First market | In 2025 the ministry announced support for the use of the models in the public sector and in defense. Its call “AI for All” of July 2026 plans a chatbot and a public agent free of charge for all citizens, paid from the national budget from 2027. The providers must run at least 50% of the service on domestic models that meet the definition above and at least 30% on domestic models of other companies, and the State’s support does not cover the part that runs on foreign models (MSIT, 2025, 2026c). | The two best teams of the third phase get priority in contracts to serve models to Serpro and to other institutions of the federal government (Nogueira, 2026). |
| What is published | At selection the teams presented open-source policies, so that other companies may use the models commercially, and the four models of the first half of 2026 were released as open source (MSIT, 2025, 2026d). | The proposal sets no rule on publishing the models. Training code and data pipelines remain the teams’ property, on the argument that firms with pipelines of their own would otherwise stay away (Nogueira, 2026). |
| Result so far | Four models of 250 to 750 billion parameters. By the ministry’s account the best model of the teams scored 47 on the international index in August 2026, against 63 for the leading model, after 32 against 51 in January; the ministry notes that the index’s criteria changed in between (MSIT, 2026d). | None: the text is a proposal. |

*Note.* Sources: MSIT (2025, 2026a, 2026b, 2026c, 2026d, 2026e) and Nogueira (2026), read at the source on 15 December 2026; the ministry’s list of English press releases was consulted on the same day.

### Public-sector AI in Latin America: 453 of 867 systems in operation are coded as law enforcement

Of the 867 public-sector AI systems in operation in 25 countries of Latin America and the Caribbean, Puerto Rico and one Inter-American entry, in version V3.2 of the dataset of Gutiérrez et al. (2026), 453 (52.2%) are coded as law enforcement. Citizen security (238) and justice (143) together account for 381 (43.9%), and facial recognition appears in 265 systems, 161 of them in Brazil (my count, with the sectors of the dataset’s classification of government sectors by the Inter-American Development Bank). The dataset counts systems, not spending, and records no supplier’s origin.

## S5.1. Every type of country can hold and bargain, the small gain size only through a joint enforcer that does not exist yet, and data brought home rest with the State (Sections 4.1 and 5.1)

Section 5.1 states that how far a country gets depends on its size and its institutions: every type of country can hold and bargain, the small can gain size only through a joint enforcer, which does not exist yet, and a base model trained from scratch is a choice for the large alone. It adds that the data and the switches that the mix brings home come to rest with the State. Section 4.1 and the legend of Table 1 point to the same evidence by type of country. Table S11 sets the routes against four types of country, and two notes document the missing enforcer and the custody of data at home.

**Table S11. Every type of country can hold and bargain, a base model trained from scratch is a choice for the large alone, and the small have no joint enforcer yet to borrow size from.** What each route reaches, by type of country, as practiced in November 2026 and within reach.

| Type of country | Import the service (rent): where it stands | Import the product (hold) | Negotiate the terms of use (bargain) | Import substitution and export (make) |
| --- | --- | --- | --- | --- |
| Large, with a domestic capital market (India, Brazil) | India met offers at no money price, the providers’ entry downstream and a suspension within 18 months, and answered by hedging toward open and domestic models (S3.3). In Brazil, about 215 million messages a day were sent to ChatGPT by August 2026 (OpenAI, 2026h) | Feasible on hardware the country owns; Brazil is among the five countries for which advanced chips need a US license since 19 November 2026 (S4.1) | Rules with bite from market size: Brazil’s order of 2024 on training (ANPD, 2024a, 2024b); India’s rule of 2016 against discriminatory tariffs for data services (TRAI, 2016) | Within reach if the State pays the compute; slow spending and capacity built ahead of demand bind first (Table S9) |
| Middle income without deep | The tier of managed services: Chile’s | Adaptation on rented cloud, with | Purchase terms for State data in new | Base models trained from scratch out of reach; |

| Type of country | Import the service (rent): where it stands | Import the product (hold) | Negotiate the terms of use (bargain) | Import substitution and export (make) |
| --- | --- | --- | --- | --- |
| capital for AI (Chile and the partners of LatamGPT, Kazakhstan, Thailand, Egypt, Viet Nam, Malaysia, Indonesia) | memorandum has no clause on training with State data, data location, continuity or price, and OpenAI’s residency regions include none in Latin America (Table S8) | the base chosen among open releases from the United States and China; serving by contract with terms of control (Table S9) | contracts, which Chile’s own guidance already advises (ChileCompra, 2026); rules with bite only together with others | demand binds first, hosting contracts decide control, and the choice of base decides the next dependence (my reading of Table S9) |
| Low and lower-middle income Africa (Kenya, Nigeria and most of the continent) | The option open to most, with gains where a service is organized around the tool; Go costs 7.5 hours of minimum-wage work in Kenya, 17.1 in Nigeria and 25.9 in Ghana (Data S2) | Importing the service at a lower price, or small models behind the frontier; a telecom group runs open weights in its own infrastructure across 18 African countries, on the operator’s terms (Orange, 2025) | Where an authority exists; data protection laws in developing countries are “rarely enforced” (World Bank, 2026a, p. 212). Shared information and common contract clauses are within reach; shared rules borrow size only with a joint enforcer (note below) | Data and very small models on donor terms; a data center anchored by a foreign firm needs guarantees that the host cannot give (Kenya, Table S9) |
| Comparators (the Gulf; Russia) | The United Arab Emirates has the highest rate of use, 64.0% (Microsoft AI Economy Institute, 2026) | The Gulf can afford its own models | (NA) | The Gulf: own models and compute on the scale of a hub, under the exporter’s license; two Emirati AI firms must become US companies by 6 April 2027, or apply for a new authorization, to keep access free of licenses (U.S. Bureau of Industry and Security, 2026a). Russia: a move toward Chinese suppliers (my reading), with a statute that requires a Russian developer for sovereign models (Russian Federation, 2026) |

*Note*. The types follow market size and the capacity to enforce. The bite of bargaining grows with both. The large are Brazil and India; Indonesia is also among the five countries named by the US license rule. A country of the second or third type can adapt and serve a held model only by contract with a regional operator or with hosts in more than one jurisdiction, and no pooled compute or joint purchasing operates yet. Hosts of foreign data centers give up most of the option of choosing between US and Chinese suppliers, because their strategy rests on chips that the United States licenses (S4.1).

## The missing joint enforcer: the one continental rule on data took nine years to gather fifteen ratifications and has no enforcement mechanism

The African Union’s Convention on Cyber Security and Personal Data Protection was adopted on 27 June 2014, and “it has taken nine years for the Convention to attract the 15 domestic ratifications required to come into force”; it “does not provide for mechanisms to support its enforcement” (ALT Advisory, 2023). By 8 July 2024, 16 of the 55 member states had ratified it; Kenya, Egypt and Ethiopia had not signed, and Nigeria and South Africa had signed without ratifying (African Union, 2024). One body with powers across member states has acted on AI. On 17 February 2026 the competition commission of the Common Market for Eastern and Southern Africa (COMESA) opened an investigation of Meta Platforms Ireland over WhatsApp Business terms that shut general-purpose AI services out, and no decision was reported by 9 March 2026 (allAfrica, 2026; Aralu, 2026). That case concerns access for AI providers, not data, and for rules on data I found no joint enforcer.

## Data brought home: a State’s own data center can be built by a Chinese vendor on a Chinese loan, and Brazil’s data authority can warn public bodies but not fine them

In Senegal and Kenya the State’s own data center was built by Huawei on Chinese concessional loans. In Senegal, Huawei was “the contractor responsible for implementation” of the national data center at Diamniadio, on a loan of RMB 1.05 billion from the Export-Import Bank of China signed on 8 February 2018; the center was put into service on 22 June 2021, and the government announced plans to transfer government data to it (AidData, 2018). In Kenya, Huawei was the contractor of the national cloud data center at Konza, on a loan of RMB 1.225 billion (Ksh 17 billion) from the same bank of April 2019; its first phase was completed on 23 July 2020, and ministries announced that they would migrate their data (AidData, 2019). Custody by location alone would thus move State data from a US provider’s business terms into a facility that Huawei built on a Chinese State loan, which is why custody is better defined as keys and logs held by the State. An auditor other than the custodian is needed because the data authority may lack the means to sanction the State. Brazil’s data protection law lets its authority apply to public bodies the sanctions in items I, IV, V, VI, X, XI and XII of its Article 52, and items II and III, the simple and the daily fine, are not in that list (Brasil, 2019, Art. 52, § 3º; that these two items are the fines comes from the compiled law). The authority’s first sanction, on 6 July 2023, almost five years after the law of 14 August 2018, was a warning and a fine of R$14,400 on one private firm (Urupá, 2023).

## S5.3. What a country loses is unmeasured, the balance of payments does not separate payments for AI services, and one of eight indicators has a value (Sections 2.4 and 5.3)

Section 2.4 states that what a country loses by using AI on terms set abroad is not measured yet. Section 5.3 states that the balance of payments does not separate payments for AI services from other computer services, and that of eight indicators that would track the mix, one has a measured value, the hours of minimum-wage work of Figure 3, and four more would fit into one module of an existing household and enterprise survey. Table S12 lists the quantities that these claims need and that no source measures, and Table S13 the eight indicators.

**Table S12. The quantities that would show what a country loses on terms set abroad are unmeasured, and each has a route to measure it.** Quantity, the term of use it bears on, the claim it would test, what is on record in November 2026 and the route to measure it.

| Quantity | Term of use | Claim it would test | On record | Route to measure it |
| --- | --- | --- | --- | --- |
| Where the content of training corpora was written | Who learns | Whether the periphery’s content is a large or a small share of what trains the models | Languages only: at least 4.5% of Common Crawl’s crawl of October 2026 is in languages written almost only in developing countries; English (42.56%) is unlocated (Table S3) | A random sample of a public pre-training corpus coded by the country of each site’s owner or author; a country field in the summaries of training content that the EU’s AI Act requires |
| What platforms take in, by country and type of account | Who learns | How much usage data the periphery supplies, given that only individual accounts feed training by default | Users and traffic by country only | Each platform’s training content by country; use by country and type of account; regulators that have acted, such as Brazil’s, are the likeliest route |
| Who owns what deployments build | Who learns | Whether the know-how built in deployment stays with the provider | Allocated in statements of work that no provider publishes | The contracts of public buyers in developing countries; the partnerships of large IT service firms |
| A market value of the data and attention of users who pay no money | Who is paid | Whether the exchange in kind is a net drain | Only the advertising leg is projected (S3.3); the training leg has no estimate | Revenue per user by region; license prices for comparable data; a survey of willingness to accept in a developing country |
| Payments for AI services by country | Who is paid | Whether applications on rented models earn or save the foreign exchange they cost | No line in the balance of payments, which records them among computer services; only an upper bound (S2.3) | The IMF and World Bank series for telecommunication, computer and information services and for charges for the use of intellectual property; the central-bank series of India, China and Brazil; the providers’ geographic notes in their filings |

| Quantity | Term of use | Claim it would test | On record | Route to measure it |
| --- | --- | --- | --- | --- |
| Flows to Chinese providers, in money and in data | Who is paid; who learns | China’s share of the bill and of the data | Nothing measured; DeepSeek states that it trains on users’ data (Table S4) | Disclosures by Chinese developers |
| The domestic share of value added in spending on AI | Who is paid | Whether building on rented models keeps income at home | “the domestic employment effects of AI spending remain unmeasured” (Ahn, 2026b) | “domestic value-added, supplier-employment and cross-border-payment evidence”, in Ahn’s words (Ahn, 2026b) |
| Consumer surplus outside the United States | Who is paid | How large the users’ gains are where the terms are set abroad | Estimated for the United States only (Brynjolfsson et al., 2026) | A panel on willingness to accept in Brazil, India or Kenya; the end of India’s year of Go at no money price as a test of willingness to pay |
| The cost of leaving a provider once a history of use is stored | Who may withdraw | Whether leaving grows costlier with use | Plausible and unmeasured | Churn and renewals as India’s years of Go at no money price end |
| The share of AI firms owned from developing countries | Who is paid | Whether the periphery shares in the rents as owners | Custodial data cannot attribute ownership | (NA) |

*Note*. “Unmeasured” means that no source read for this review measures the quantity; it does not mean that the quantity is zero.

**Table S13. Of eight indicators that would track the mix, one has a measured value for a developing country, and four would come from one survey module.** Indicator, the term of use it tracks, its value in 2026 and how it could be measured.

| No. | Indicator | Term of use | Value in 2026 | How it could be measured |
| --- | --- | --- | --- | --- |
| 1 | Share of public workloads that run, or could run within weeks, on held open weights; share of new State contracts for AI with clauses on more than one vendor, portability, notice before withdrawal and price review | Who may withdraw | Unmeasured | Procurement records and the agreements that governments publish |
| 2 | Share of adults and of firms that used an AI assistant in the past month | All three, through use | No national survey value | A module added to an existing household and enterprise survey |
| 3 | Share of the revenue of AI-enabled services booked by domestically owned firms | Who is paid | Unmeasured | The enterprise module |
| 4 | Share of users who have turned model training off | Who learns | Unmeasured; that most individual accounts sit on the default setting is plausible | The household module |
| 5 | Payments for AI services, recorded as computer services, against the exports and import savings that AI enables | Who is paid | Payments to the two largest developers: at most about US$9 billion in 2025, for all developing countries; no savings or exports measured (S2.3) | The balance-of-payments series of Table S12 |

| No. | Indicator | Term of use | Value in 2026 | How it could be measured |
| --- | --- | --- | --- | --- |
| 6 | Firms moving from integrating rented models to fine-tuned or small models of their own | Who learns | Unmeasured | The enterprise module |
| 7 | Use of public compute | Who may withdraw | About a fifth of the GPUs of India’s mission reported in use in March 2026, in a press report that names no source (Table S9) | The operators’ records |
| 8 | Hours of minimum-wage work for the lowest paid plan | Who is paid | 4.4 hours for Go in the median developing country, November 2026 (Figure 3; Data S2) | Data S2, updated each year |

*Note.* Indicator 7 has an unsourced press estimate and indicator 5 an upper bound. Indicators 2, 3, 4 and 6 come from one module added to an existing household and enterprise survey, which a ministry can run without the providers, and indicator 1 from procurement records. The concentration of spending on models (Table S6) would need the providers’ sales by country, which a ministry cannot compel. 2026 is the baseline year; without a comparison, none of the eight would show that the mix, rather than prices or new releases, moved it.

## S5.4. The saying of the good servant and the bad master was said of water, fire, money and the mind long before artificial intelligence (Section 5.4)

Section 5.4 states that the saying in its heading was said of water and fire, of money and of the mind long before it was said of artificial intelligence. The history of the saying follows.

The saying that something is a good servant but a bad master has changed its subject many times. The idea already appears in Roman moral writing about wealth: Horace held that “money stored up is for each his lord or his slave” (Horace, ca. 20 B.C.E./1926, Epistles 1.10.47), and Seneca that riches are “slaves in the house of a wise man,” while in a fool’s house they are masters (Seneca, ca. 58 C.E./1889, chap. 26). The earliest English instance found so far concerns water: “water is a very good seruaunt, but it is a cruell mayster” (Bullein, 1562, as cited in O’Toole, 2015). By 1616 the formula was again applied to riches (Tilley, 1950, entry M1055), and by 1637 to fire and water, the pairing that the proverb collections recorded (Fuller, 1732, p. 58, and Monro, 1637, both as cited in O’Toole, 2015; Tilley, 1950, entry F253). Between 1674 and 1832, it was extended to fancy, zeal, the passions, the Bank, imagination, love, the press and opium (O’Toole, 2015, 2022). James Fenimore Cooper called the press “an excellent servant, but a terrible master” (Cooper, 1838, p. 125, as cited in O’Toole, 2015), and P. T. Barnum used nearly the same words again for money (Barnum, 1880/2009, Avoid Debt section). By the late twentieth century it was applied to the mind and to intelligence. B. K. S. Iyengar wrote that “intelligence, like money, is a good servant but a bad master” (Iyengar, 1981, p. 85, as cited in Kluth, 2009). The line “the mind is a wonderful servant but a terrible master” is often credited to Robin Sharma, who uses it in his fable The Monk Who Sold His Ferrari (Sharma, 1996, as cited in Radiolab, 2013). In his 2005 commencement address at Kenyon College, David Foster Wallace referred to it as “the old cliché” (Wallace, 2005, as cited in Gates, 2008). In the 2020s, the subject became artificial intelligence, as when Sabine Verheyen, chair of the European Parliament’s Committee on Culture and Education, stated that “Artificial Intelligence is a good servant but a bad master” (EPP Group, 2021). Read as a sequence, the subjects roughly follow the dominant concerns of their periods: the elements, the faculties examined in seventeenth- and eighteenth-century moral writing, the press and money of the nineteenth century, the mind in twentieth-century spiritual and self-help writing, and now artificial intelligence. Iyengar’s line concerned human intelligence and the AI-era version concerns machine intelligence; joining the two, I take the liberty of arguing that in the AI paradigm intelligence is a great servant but a terrible master. Verheyen spoke of people and their machines, where a teacher should oversee the tool (EPP Group, 2021). The article applies the saying to countries: there the three terms of use say which of the two an imported intelligence is (Section 5.4).